\documentclass[a4paper,11pt]{article}
\usepackage{jheppub}
\usepackage{lineno}
\usepackage{slashed}

\makeatletter
\newcommand*\bigcdot{\mathpalette\bigcdot@{1.0}}
\newcommand*\bigcdot@[2]{\mathbin{\vcenter{\hbox{\scalebox{#2}{$\m@th#1\bullet$}}}}}
\makeatother

\title{Towards an understanding of the standard model: a geometrically-natural discretization of Pati-Salam}

\author[a,b]{Latham Boyle}
\author[a]{and Vatsalya Vaibhav}
\affiliation[a]{Higgs Centre for Theoretical Physics, James Clerk Maxwell Building, Edinburgh EH9 3FD, UK} 
\affiliation[b]{Perimeter Institute for Theoretical Physics, Waterloo, Ontario N2L 2Y5, Canada}

\emailAdd{latham.boyle@ed.ac.uk, vatsalya.vaibhav@ed.ac.uk}

\abstract{Building on work by Catterall and collaborators, we present a new argument: (i) that reduced Kahler-Dirac spinors (spinors with a dual interpretation as differential forms) are uniquely suited for describing massless chiral fermions in a physically correct and geometrically natural way; (ii) that the minimal consistent set of such fermions has the same degrees of freedom as a single standard model generation (including right-handed neutrinos); and (iii) that, strikingly, this minimal set inherently transforms like a single generation of fermions under the Pati-Salam gauge group (including the local Lorentz group): $G_{PS}=Spin(4)\times SU(4)\times SU(2)_R\times SU(2)_L$. We then propose a new, geometrically-natural discretization scheme for this theory which, in contrast to previous schemes, formally exactly preserves the gauge symmetry $G_{PS}$, which acts locally on-site. Although the chiral part of the gauge group turns out to decouple in this discretization scheme (in keeping with the Nielsen-Ninomiya theorem), the scheme is interesting because it provides a novel geometric picture for how spinors and spacetime fit together, and suggests further clues toward a non-perturbative, geometrical understanding of the standard model and its origin.}

\begin{document}
\maketitle
\flushbottom

\section{Introduction: What are fermions trying to tell us?}
\label{Sec:Introduction}

In the 1970s, Wilson introduced the idea of lattice gauge theory \cite{Wilson:1974sk}.  The underlying reason this idea works so well, particularly for bosonic fields, is that, in Wilson's scheme, the bosonic fields sit on the lattice in a geometrically natural way: the zero-forms (scalar fields) live on the zero-dimensional vertices, the one-forms (gauge fields) live on the one-dimensional links, the two-forms (field strengths) live on the two-dimensional plaquettes, etc.  In this way, the formalism secretly takes advantage of the beautiful theory developed by topologists over the past century, for decomposing (or ``discretizing'') manifolds and differential forms in terms of simplicial (or cell or CW) complexes, chains and co-chains (as reviewed below), such that topological properties (homology, cohomology, Poincare duality, \ldots), Stokes' theorem, and other crucial features are exactly preserved \cite{desbrun2005discreteexteriorcalculus, Sen:2000ez, farr2010numerical}.

By contrast, in the standard formulation, fermions (described by spinor fields) do not have a correspondingly geometrically natural discretization (they are usually just taken to live on the vertices of the lattice, as if they were ordinary zero-forms); and, related to this, their discretization immediately leads to problems -- most famously, the fermion doubling problem \cite{Wilson:1974sk} in which, if we start with a single Dirac fermion, naively discretize it, and then take the continuum limit, we instead recover $2^d$ fermions, a 16-fold redundancy in $d=4$ dimensions! The fermion doubling problem also has other aspects: a particularly deep one is the Nielsen-Ninomiya theorem \cite{Nielsen:1980rz, Nielsen:1981xu, Nielsen:1981hk}, which states that if we discretize a {\it chiral} gauge theory (like the standard model), then (under four simple and natural assumptions), the continuum limit of this discretized theory is {\it no longer chiral}, \textit{i.e.}, after discretization, every left-chiral fermion that transforms in a certain representation under the gauge group now has a right-chiral partner that transforms the same way.  

\textit{These issues suggest we may be missing something important about the geometry of spinors and spacetime, and how they relate to one another.}

A promising step was taken around early 1980s \cite{Becher:1982ud, Banks:1982iq, Rabin:1981qj, benn1983fermions}, when lattice gauge theorists began to consider Kahler-Dirac (KD) fermions \cite{kahler, Iwanenko:1928zz}, where spinor fields are recast as differential forms, so that they then admit a geometrically natural discretization, like their bosonic counterparts.  They noticed \cite{Rabin:1981qj, Becher:1982ud} that, on a hypercubic lattice, this discretization scheme reduces to (and provides a geometric explanation for) the still-popular ``staggered fermion'' discretization scheme \cite{Susskind:1976jm}, and generalizes this scheme to arbitrary discretizations (cell complexes) in arbitrary curved spacetime manifolds, in a way that ensures compatibility between the continuum and discretized theories: they have the same number of degrees of freedom (they both describe four ordinary Dirac fermions), as well as the same (co)homological properties, number of zero modes, and anomalies.\footnote{For an introduction to the other approaches to discretizing fermions on the lattice including Wilson fermions, the Ginsparg-Wilson, overlap fermions, and domain wall fermions, see \cite{Kaplan:1992bt, Ginsparg:1981bj, Luscher:1998du, Craig:2026gjm, Karsten:1980wd, Wilson:1975id, Neuberger:1997fp}.}

Initially, KD fermions were interpreted (like staggered fermions) as a partial solution to the fermion doubling problem -- {\it i.e.} as a way to simulate a single Dirac fermion, such that the naive 16-fold redundancy mentioned above is reduced to a smaller 4-fold redundancy (which must then be compensated for at the end of a simulation in a rather ad-hoc way, by taking the fourth-root of the fermion determinant $Det(\slashed{D})$ -- the so-called ``fourth-root trick'').  However, this interpretation is at odds with the geometric underpinning of the KD theory, and the natural compatibility it offers between the continuum and discrete theories.

In recent years, though, a new interpretation of KD fermions has emerged.  Catterall and collaborators \cite{Butt:2021brl,Catterall:2023nww,Catterall:2024jps,Catterall:2025vrx} have argued that ``reduced'' KD fermions (the KD analogues of chiral fermions) should come in sets of four (to cancel certain anomalies and protect the masslessness of the theory), and they point out that the continuum action for such a 4-tuplet of reduced KD fermions (in Euclidean signature) has precisely the same number of degrees of freedom, and the same symmetry (and transforms in the same representation) as a single generation of standard model fermions in the Pati-Salam model \cite{Pati:1974yy, Baez:2009dj}!\footnote{The Pati-Salam model  is a left-right-symmetric, but still chiral, unified extension of the standard model, which has the same number of fermions as the standard model (including right-handed neutrinos), but these fermions transform under a larger gauge symmetry: the left-handed fermions transform under the usual $SU(2)_L$ gauge symmetry, but now the right-handed fermions also transform under an independent $SU(2)_R$ gauge symmetry; and the leptons in a given generation are interpreted as the fourth color of the quarks in that generation, so that the usual $SU(3)$ gauge symmetry of the standard model is promoted to $SU(4)$.}  This suggests that, instead of using a single KD fermion to describe a {\it single} Dirac spinor (since it instead describes four Dirac spinors, and then requires the awkward fourth-root trick), we should instead consider a set of {\it four} reduced KD spinors, which seem perfectly suited to describe the 16 Weyl spinors in a generation of standard model fermions, with no doubling.

Despite this promising starting point, previous attempts to discretize this theory (without introducing doublers) have run into difficulties coming from the fact that the internal or spacetime gauge symmetries of the Pati-Salam symmetry are either broken, or do not act locally on-site, or both \cite{Butt:2021brl,Catterall:2023nww,Catterall:2024jps,Catterall:2025vrx}.  

In this paper, we attempt to clarify and make progress on this puzzle:  

First, we reformulate and clarify the continuum argument that, in order to describe massless fermions geometrically, one is naturally led to a generation of 16 Weyl fermions that transform under the Pati-Salam gauge group (including local Lorentz symmetry) $G_{PS}=Spin(4)\times SU(4)\times SU(2)_R\times SU(2)_L$.  Although we reach the same conclusion, our logic is different, and strengthens the case.\footnote{Whereas the earlier arguments in \cite{Butt:2021brl, Catterall:2023nww,Catterall:2024jps,Catterall:2025vrx} ultimately relied on the diagonal/twisted action of the local Lorentz group, and associated chiral anomaly, we also include the anomalies associated with the left-acting local Lorentz group. We can then argue as follows: the necessary cancellation of the Witten anomaly requires an even number of copies of the reduced KD spinor; and then {\it also} forbidding a bilinear mass term for the spinors requires at least {\it four} copies, which automatically carry the desired Pati-Salam symmetry and representation.}  Moreover, we find the geometry is also compatible with another possible gauge group: $G_{LR}=Spin(4)\times SU(3)\times SU(2)_R\times SU(2)_L\times U(1)_{B-L}$ (the minimal left-right-symmetric gauge group, a subgroup of $G_{PS}$, corresponding to another well-known, and more minimal, extension of the standard model).  

Relatedly, we clarify the physical inequivalence of the spinor and $p$-form formulations of the theory: unlike the spinor formulation, the $p$-form formulation violates reflection-positivity and spin-statistics. This sharpens the point that it is the spinor formulation that one really wants to discretize (and that displays the above-mentioned Pati-Salam or minimal-left-right-symmetric gauge symmetry). However, previous attempts to discretize the theory usually first revert to the $p$-form formulation (since it admits a clear doubler-free geometrical discretization) \cite{Butt:2021brl, Catterall:2023nww, Catterall:2024jps, Catterall:2025vrx}.  But this has the effect of tying together three groups -- the diffeomorphism group, the local Lorentz group, and the $SU(2)_R\times SU(2)_L$ part of the internal gauge group -- so that, when the diffeomorphism group is broken by discretizing on a lattice (or cell complex), the other two groups are broken as well.  

Next, we suggest a new discretization scheme which instead exactly preserves the full local gauge group $G_{PS}$ (or $G_{LR}$), including the local Lorentz group $Spin(4)$, while also preserving the geometric/$p$-form-related character of the discretization (and the corresponding lack of fermion doublers).

Unfortunately, this discretization scheme does not really resolve the problem with previous schemes: by a certain change of variables, we find that the fermions really only transform under the subgroup of the full symmetry group $G_{PS}$ in which the local Lorentz group $Spin(4)$ and the $SU(2)_R\times SU(2)_L$ part of the internal gauge group are ``twisted'' or locked together, just as in the polyform theory, revealing the rest of the symmetry to arise by a kind of ``compensator'' or ``Stueckelberg'' construction.  (We emphasize that this is true in this discretization scheme, but not in the continuum theory.)  Relatedly, although the fermions are not doubled, the chiral part of the gauge group decouples from them (in keeping with the Nielsen-Ninomiya theorem).

However, this new discretization scheme is still very interesting, and possibly a step in the right direction.  It provides an intriguing and novel geometric picture for how spacetime, gravity, gauge fields, and fermions fit together in a general cell complex -- a picture that only works for a small number of theories strikingly close to the standard model (that is, Pati-Salam and closely related theories).  

Moreover, it suggests possible hints about how to make further progress.  In particular, as we have mentioned, a compensator/Stueckelberg field $\alpha$ must be introduced to make the discretization work.  A particular non-zero value of this field (or its vev $\langle\alpha\rangle$) may be thought of as a particular locking of the local Lorentz group $Spin(4)$ to the internal gauge group $SU(2)_L\times SU(2)_R$.  An interesting question is whether, by promoting this field to a genuinely independent dynamical field in the path integral, one might obtain a phase where $\langle \alpha\rangle=0$, the symmetries become unlocked, and the full desired symmetry is obtained.  Relatedly, a certain quantity built from the compensator ($\bar{\alpha}\alpha$) transforms like a scalar field and may play the role of a Higgs field in this theory.  And this, in turn, may suggest a new picture for how the Higgs field and the Wick rotation from Euclidean to Lorentzian signature are intertwined.

\section{The continuum theory}
\label{Sec:The continuum theory}

\subsection{Differential forms}
\label{Sec:Differential forms}

To make our presentation more self-contained, and establish notation, we begin with a brief review of differential forms.  For more detail see {\it e.g.}\ \cite{Nakahara:2003nw, Wald:1984rg}.

Let $\Omega_{p}({\cal M})$ denote the space of differential $p$-forms on a smooth $n$-dimensional manifold ${\cal M}$. A $p$-form $\varphi\in\Omega_{p}({\cal M})$ looks like $\varphi= \varphi_{\mu_{1}\mu_{2}...\mu_{p}} dx^{\mu_{1}}\wedge dx^{\mu_{2}}\wedge ...dx^{\mu_{p}}$, where $\wedge$ is the anti-symmetric wedge product $dx^{\mu}\wedge dx^{\nu}=-dx^{\nu}\wedge dx^{\mu}$ so $\varphi_{\mu_1\ldots\mu_{p}}$ is completely antisymmetric under index permutations.  

A $\mathbb{K}$-valued $p$-form $\omega$ (where {\it e.g.}\ $\mathbb{K}= \mathbb{R}$ or $\mathbb{C}$) may be integrated over a $p$-dimensional region $\Omega\subset{\cal M}$ to obtain a number (in $\mathbb{K}$): $\int_{\Omega}\omega\in \mathbb{K}$.

For simplicity, we will henceforth restrict our attention to the case where ${\cal M}$ is a compact, closed, orientable manifold, with a Riemannian (positive-definite) metric $g_{\mu\nu}$. The metric induces a local (point-wise) inner product between two $p$-forms $\omega$ and $\varphi$: $\langle\langle\omega,\varphi\rangle\rangle=\omega_{\mu_1\ldots\mu_p}\varphi^{\mu_1\ldots\mu_p}$.  One then defines the Hodge $\star$ operator as the linear operator from $p$-forms to $(n-p)$-forms such that, for two $p$-forms $\omega$ and $\varphi$, 
\begin{equation}
    (\star \omega)\wedge \varphi=
    \langle\langle \omega,\varphi\rangle\rangle {\rm vol}\,,
\end{equation}
where ${\rm vol}$ denotes the volume form on ${\cal M}$.\footnote{Note: it is more conventional in mathematics to define $\star$ via $\omega\wedge \star\varphi=\langle\langle\omega,\varphi\rangle\rangle{\rm vol}$ (with $\star $ on the right-hand side of the wedge).  Our alternate convention (with $\star$ on the left-hand side of the wedge) is chosen to better match physicists' conventions for the inner product, and to remove certain inconvenient powers of $(-1)$ that otherwise appear when discretizing below.} One can check that $\star\star=(-1)^{p(n-p)}$. This induces a global (Hodge) inner product between $p$-forms on ${\cal M}$:
\begin{equation}
  \label{inner_prod_polyform}
    \langle \omega,\varphi\rangle
    =\int_{{\cal M}} (\star \omega^{\ast})\wedge \varphi\,,
\end{equation}
where $\omega^{\ast}$ denotes the complex conjugate of $\omega$ (if $\omega$ is a complex $p$-form).

The exterior derivative $d:\Omega_{p}({\cal M})\to\Omega_{p+1}({\cal M})$ (a generalized ``curl'' operator) maps a $p$-form $\omega=\omega_{\mu_1\ldots\mu_p}dx^{\mu_1}\wedge\ldots\wedge dx^{\mu_p}$ to the $(p+1)$-form $d\omega=\partial_{\mu_0}\omega_{\mu_1\ldots\mu_p}dx^{\mu_0}\wedge\ldots\wedge dx^{\mu_p}$. It obeys the graded Leibniz rule $d(\omega\wedge\varphi)=(d\omega)\wedge \varphi+(-1)^{p}\omega\wedge (d\varphi)$, is nilpotent $d^{2}=0$, and satisfies Stokes' theorem $\int_{\Omega} d\omega=\int_{\partial\Omega}\omega$, where $\partial\Omega$ is the boundary of $\Omega$.

The codifferential $\delta:\Omega_{p+1}({\cal M})\to\Omega_{p}({\cal M})$ (a generalized ``divergence'' operator) is another linear differential operator that maps $(p+1)$-forms to $p$-forms, and may be defined as the adjoint of $d$ with respect to the global inner product on forms: $\langle \delta\omega,\varphi\rangle=\langle\omega,d\varphi\rangle$.  It thus also satisfies $\delta^{2}=0$ and acts on the $(p+1)$-form $\omega$ as $\delta=(-1)^{(p+1)(n-p)}\star d\,\star$ (which, in even dimension $d$, reduces to $\delta=\star\,d\,\star$).\footnote{This is obtained by applying the Leibniz rule to $d(\star\omega \wedge \varphi)$, integrating both sides, and using Stokes' theorem and $\star\star=(-1)^{p(n-p)}$.}

Let $\Omega({\cal M})=\oplus_{p=0}^{n}\Omega_{p}({\cal M})$ denote the exterior algebra of differential forms on ${\cal M}$, with the product given by the wedge product $\wedge$, which extends to general differential forms, such that the wedge product of a $p$-form $\omega\in\Omega_{p}({\cal M})$ and a $q$-form $\varphi\in\Omega_{q}({\cal M})$ satisfies $\omega\wedge\varphi=(-1)^{pq}\varphi\wedge\omega$. A generic element $\Phi\in\Omega({\cal M})$ is a ``polyform'':
\begin{equation}
  \label{Phi_polyform}
    \Phi=\sum_{p=0}^{n}\Phi_{\mu_{1}\ldots\mu_{p}}dx^{\mu_{1}}\wedge\ldots\wedge dx^{\mu_{p}}
\end{equation}
({\it i.e.}\ a 0-form plus a 1-form plus\ldots).  

The inner product $\langle\;,\;\rangle$ (\ref{inner_prod_polyform}) extends from $p$-forms to polyforms in the natural way: if we interpret $\omega$ and $\varphi$ in Eq.~(\ref{inner_prod_polyform}) as polyforms, the only terms in the wedge product $(\star\omega^*)\wedge\varphi$ that contribute non-vanishingly to the integral are the terms of the right order to be integrated over ${\cal M}$ ({\it i.e.}\ the $d$-form terms); or, in other words, the inner product between a $p$-form and a $q$-form vanishes if $p\neq q$.

While the inner product $\langle\;,\;\rangle$ is {\it skew-linear} ({\it i.e.}\ anti-linear in its first argument, and linear in its second argument), for formulating the Euclidean space fermion action, it will be natural to introduce a symmetric {\it bi-linear} form $(\;,\;)$:
\begin{equation}
  \label{bilinear_form_polyform}
  (\omega,\varphi)=\langle\omega^{\ast},\varphi\rangle
\end{equation}
which is complex-linear in both its arguments.

\subsection{Kahler-Dirac fermions}
\label{Sec:Kahler-Dirac fermions}  
  
We now present a brief introduction to Kahler-Dirac fermions. The Kahler-Dirac equation first showed up in the foundational paper by Ivanenko and Landau \cite{Iwanenko:1928zz}, but the Kahler-Dirac operator as an operator on the space of polyforms was later rediscovered by Kahler \cite{kahler}. (For more details, see {\it e.g.}\ \cite{Montvay:1994cy}.)  The {\it KD action} is described by:
\begin{equation}
\label{KD_action_polyform}
    S_{KD} = (\bar{\Phi},(K+m)\Phi)=\int\limits_{\mathcal{M}} \star\bar{\Phi}\wedge(K+m)\Phi
\end{equation}
where $\Phi$ is a complex polyform field (\ref{Phi_polyform}) and $\bar{\Phi}$ is an independent polyform field (following the usual convention for Euclidean fermions):
\begin{equation}
    \bar{\Phi}=\sum_{p=0}^{n}
    \bar{\Phi}_{\mu_{1}\ldots\mu_{p}}dx^{\mu_1}\wedge\ldots\wedge dx^{\mu_p}\,.
\end{equation}
The {\it KD operator} is given by:
\begin{equation}
  \label{KD_operator}
    K=d-\delta\,,
\end{equation}
and satisfies $K^{2}=-\Delta$ where $\Delta=d\delta+\delta d$ is the Laplacian on $p$-forms (also known as the ``Hodge Laplacian'' or ``Laplace-de Rham operator'').  

Varying the action with respect to $\bar{\Phi}$ yields the \textit{KD equation}:
\begin{equation}
  \label{KD_eq_polyform}
    (K+m)\Phi=0.
\end{equation}

The fact that $K$ is a linear differential operator that squares to (minus) the Laplacian suggests that it must be related to the Dirac operator.  To understand the relation, let us begin in 4D flat (Euclidean) space, where $x^{\mu}$ are four Cartesian coordinates, and the $\gamma^{\mu}$ are four $4\times 4$ hermitian matrices that form the irreducible representation of the Clifford algebra $\{\gamma^{\mu},\gamma^{\nu}\}=2\delta^{\mu\nu}$.\footnote{Explicitly, a convenient choice (written in $2\times2$ block form) is $\gamma^{0}=\left(\begin{array}{cc} 0 & 1 \\ 1 & 0 \end{array}\right)$,
$\gamma^{j}=\left(\begin{array}{cc} 0 & i\sigma^{j} \\ -i\sigma^{j} & 0 \end{array}\right)$ for $j=1,2,3$, where $\sigma^{j}$ are the usual Pauli $\sigma$ matrices.}  Then, if we make the substitution $dx^{\mu}\to\gamma^{\mu}$, each polyform field $\Phi$ (\ref{Phi_polyform}) is mapped $\Phi\to\Psi$ to a $4\times 4$ matrix field $\Psi$ (the corresponding KD spinor) given by:
\begin{equation}
  \label{Psi_polyform}
    \Psi=\sum_{p=0}^{n} \Phi_{\mu_{1}\ldots\mu_{p}}\gamma^{[\mu_1}\ldots\gamma^{\mu_{p}]}
\end{equation}
where square brackets denote antisymmetrization over indices. This substitution corresponds to the fact that, although the exterior algebra and Clifford algebra are not isomorphic as algebras, there is a natural isomorphism between them as graded vector spaces (variously referred to in the math literature as the ``Chevalley identification,'' ``Chevalley isomorphism,'' ``symbol map,'' or ``quantization map''), with the $p$-forms in one corresponding to the $p$-forms in the other.

One can check that, under this map, we have 
$K\Phi \to \gamma^{\mu}\partial_{\mu}\Psi$, so that the KD operator $K$ (\ref{KD_operator}) becomes the Euclidean Dirac operator:
\begin{equation}
    \slashed{\partial}=\gamma^{\mu}\partial_{\mu},
\end{equation}
and the polyform KD equation (\ref{KD_eq_polyform}) becomes the spinor KD equation:
\begin{equation}
  \label{KD_eq_spinor}
    (\slashed{\partial}+m)\Psi=0\,.
\end{equation}
Moreover, the polyform inner product $\langle \Phi,\Phi'\rangle$ (\ref{inner_prod_polyform}) becomes the KD spinor inner product:
\begin{equation}
  \label{inner_prod_spinor}
  \langle \Psi,\Psi'\rangle=
  \frac{1}{4}\int d^{4}x{\rm Tr}[\Psi^{\dagger}\Psi'],
\end{equation}
therefore, the polyform KD action (\ref{KD_action_polyform}) gets mapped to the spinor KD action: 
\begin{equation}
  \label{KD_action_spinor}
    S_{KD} = \frac{1}{4}\int d^{4}x\,{\rm Tr}[\bar{\Psi}(\slashed{\partial}+m)\Psi]\,,
\end{equation}
where $\Psi$ is given by (\ref{Psi_polyform}) and $\bar{\Psi}$ is given by:
\begin{equation}
    \bar{\Psi}=\sum_{p=0}^{n}\bar{\Phi}_{\mu_1\ldots\mu_p}\gamma^{[\mu_p}\ldots\gamma^{\mu_1]}\,.
\end{equation}

\subsection{Symmetry and Spin-Statistics}
\label{Sec:Symmetry and Spin-Statistics}

Now we turn to a subtle but important point: does a Kahler-Dirac field ($\Phi$ or $\Psi$) describe a boson or a fermion, and how does the answer relate to the spin-statistics theorem?  The point is confusing because, on the one hand, the polyform KD equation (\ref{KD_eq_polyform}) and KD action (\ref{KD_action_polyform}) are formulated in terms of p-form fields, which are ordinarily bosonic; but, on the other hand, the spinor KD equation (\ref{KD_eq_spinor}) is just four independent copies of the ordinary Dirac equation ({\it i.e.}\ it says that each $4\times1$ column of the $4\times4$ KD spinor field $\Psi$ independently satisfies the Euclidean Dirac equation); and the spinor KD action (\ref{KD_action_spinor}) is similarly just the sum of four copies of the Dirac action (one for each column of $\Psi$), describing four independent Dirac spinors.

In short, the answer is that the theories described by $\Phi$ and $\Psi$ are inequivalent.  The polyform version of the theory described by $\Phi$ does not make sense as a quantum theory: it does not admit a quantization that is reflection-positive (in the usual sense, see also \cite{Boyle:2025vyl, Catterall:2026rew}) and compatible with the spin-statistics theorem (reflection around a Cauchy slice for the polyform field is given by $\Phi\rightarrow\gamma^0\Phi \gamma^0$). By contrast, the spinor version of the theory described by $\Psi$ {\it does} make sense as a quantum theory: it admits a quantization that is reflection-positive and compatible with the spin-statistics theorem (reflection for the spinor field is given by $\Psi\rightarrow\gamma^0\Psi$)~\cite{Sharatchandra:1981si}, and it describes a {\it fermion}.  Moreover, because it transforms under a certain ``twisted'' action of the Lorentz group {\it as if} it were a polyform field (even though it really is not!), it admits a geometrically natural discretization.  Now let us unpack this answer in more detail.

For starters, to see that the KD spinor field $\Psi$ is indeed \textit{fermionic}, we begin by recalling how this conclusion is reached for an ordinary Dirac spinor field $\psi$.  In Lorentzian signature, we demand that the energy eigenstates have both positive norm and energy bounded below (or, on the Euclidean side, we demand that the theory satisfies reflection positivity and cluster decomposition), and we find that these requirements force $\psi$ to satisfy canonical {\it anti-commutation} relations rather than commutation relations (or, equivalently, in the path integral formulation, they force the four components of the $4\times1$ field $\psi$ to be valued in anti-commuting {\it Grassmann}-numbers rather than commuting $c$-numbers). Similarly, since the spinor KD action (\ref{KD_action_spinor}) is just a sum of four copies of the Euclidean Dirac action, reflection positivity again forces the components of the $4\times4$ spinor KD field $\Psi$ to be Grassmann-valued.  By contrast, there is no quantization of the Euclidean KD polyform field $\Phi$ that is reflection positive and Euclidean-symmetric in a sense that is compatible with its polyform interpretation. 

To understand these points more clearly, let us look more closely at the symmetries of the two formulations (\ref{KD_action_polyform}) and (\ref{KD_action_spinor}). 

First consider the polyform KD action (\ref{KD_action_polyform}): still restricting attention to Euclidean space and Cartesian coordinates, it is invariant under a rotation $x^{\mu}\to \Lambda^{\mu}_{\;\;\nu}x^{\nu}$ with $\Lambda\in SO(4)$, where $\Phi_{\mu_1\ldots\mu_p}\to\Phi_{\nu_1\ldots\nu_p}{(\Lambda^{-1})^{\nu_1}}_{\mu_1}\ldots{(\Lambda^{-1})^{\nu_p}}_{\mu_p}$.  Using the identity $(\Lambda^{-1})^{\mu}_{\;\;\nu}\gamma^{\nu}=U_{\Lambda}\gamma^{\mu}U_{\Lambda}^{\dagger}$, where $U_{\Lambda}\in{\rm Spin}(4)$ denotes the Dirac spinor representation $(\frac{1}{2},0)\oplus(0,\frac{1}{2})$ of $\Lambda$, we see that this corresponds to the following $Spin(4)$ symmetry of the spinor KD action (\ref{KD_action_spinor}):
\begin{equation}
  \label{KD_global_symmetry_polyform}
  x^{\mu}\to \Lambda^{\mu}_{\;\;\nu}x^{\nu},\;\;
  \Psi\to U_{\Lambda}^{}\Psi U_{\Lambda}^{\dagger},\;\;
  \bar{\Psi}\to U_{\Lambda}^{}\bar{\Psi} U_{\Lambda}^{\dagger}.
\end{equation}
We check that, under this transformation, $\Psi$ indeed transforms in the polyform representation of $SO(4)$ -- a sum of integer spin representations.\footnote{It transforms as $((\frac{1}{2},0)\oplus(0,\frac{1}{2}))\otimes((\frac{1}{2},0)\oplus(0,\frac{1}{2}))=(0,0)\oplus(1,0)\oplus(\frac{1}{2},\frac{1}{2})\oplus(\frac{1}{2},\frac{1}{2})\oplus(0,1)\oplus(0,0)$: the zero form $(0,0)$ plus the one-form $(\frac{1}{2},\frac{1}{2})$ plus the two-form $(1,0)\oplus(0,1)$ plus the three-form $(\frac{1}{2},\frac{1}{2})$ plus the four-form $(0,0)$.}

However, notice that the spinor KD action (\ref{KD_action_spinor}) is actually invariant under a larger symmetry group\footnote{In fact, the action (\ref{KD_action_spinor}) is invariant under an even larger symmetry, where we replace the second factor $Spin(4)_{int}$ by the larger internal global symmetry group $SO(8)_{int}$, but this larger group won't be relevant after gravity and gauge fields are included, as explained in Sec.~\ref{Sec:Plus gravity and gauge field} below.}
\begin{equation}
  \label{G_KD}
    G_{{\rm KD}} = Spin(4)\times Spin(4)_{int}
\end{equation}
acting as the two {\it independent} transformations
\begin{subequations}
  \label{KD_global_symmetry_spinor}
  \begin{eqnarray}
  x^{\mu}\to\Lambda^{\mu}_{\;\;\nu}x^{\nu},\;\;&
  \Psi\to U_{\!\Lambda}^{}\Psi,&\;\;
  \bar{\Psi}\to \bar{\Psi}U_{\Lambda}^{\dagger} \\
  x^{\mu}\to x^{\mu},\;\;\;\;\,\!\quad&
  \Psi\to \Psi V_{int}^{\dagger},&\;\;
  \bar{\Psi}\to V_{int}\bar{\Psi}
  \end{eqnarray}
\end{subequations}
where $\Lambda\in SO(4)$ is an arbitrary Euclidean rotation, $U_{\Lambda}\in Spin(4)=SU(2)_R\times SU(2)_L$ is the corresponding spinor representation of $\Lambda$ (acting on $\Psi$ from the left), and $V_{int}\in Spin(4)_{int}=SU(2)_{int}^{R}\times SU(2)_{int}^{L}$ is an independent $Spin(4)$ rotation (acting on $\Psi$ from the right, without acting on the spacetime coordinates), and we can write
\begin{equation}
  \label{U_Lambda_V_int}
    U_{\Lambda}=\left(\begin{array}{cc}
    U_{\Lambda}^{R} & 0 \\ 0 & U_{\Lambda}^{L} \end{array}\right),\quad
    V_{int}=\left(\begin{array}{cc}
    V_{int}^{R} & 0 \\ 0 & V_{int}^{L} \end{array}\right)
\end{equation}
in terms of the four $SU(2)$ matrices $U_{\Lambda}^{R}$, $U_{\Lambda}^{L}$, $V_{int}^{R}$, and $V_{int}^{L}$.

If we regard each column of $\Psi$ as an independent Dirac spinor (with the $j$th column denoted by $\chi_{j}$), we see that the $4\times4$ matrix representation of the KD action (\ref{KD_action_spinor}) resolves the spin-statistics paradox as follows:
\begin{enumerate}
    \item The group $G_{{\rm KD}}=Spin(4)\times Spin(4)_{int}$ consists of elements of the form $(U_{\Lambda},V_{int})$.  
    \item The first factor, $Spin(4)$, consisting of elements $(U_{\Lambda},1)\in Spin(4)\times Spin(4)_{int}$, represents a {\it spacetime} symmetry, under which Euclidean spacetime transforms by an $SO(4)$ rotation $x^{\mu}\to\Lambda^{\mu}_{\;\;\nu}x^{\nu}$, while the four fields $\chi_{j}$ each transform as {\it ordinary} Dirac spinors $\chi_{j}\to U_{\Lambda}\chi_{j}$ ({\it i.e.}\ in a spin-1/2 representation, {\it not} as polyforms), in keeping with spin-statistics.    
    \item The second factor, $Spin(4)_{int}$, consisting of elements $(1,V_{int})\in Spin(4)\times Spin(4)_{int}$, represents an {\it internal} symmetry which mixes the four spinors as $\chi_j\to \chi_k (V_{int}^{\dagger})^{k}_{\;\;j}$.
    \item However, under the {\it diagonal} or {\it twisted} subgroup $Spin(4)_{diag}\subset G_{KD}$ with $V_{int}=U_{\Lambda}$, consisting of elements of the form $(U_{\Lambda},U_{\Lambda})\in Spin(4)\times Spin(4)_{int}$, where the left-acting spacetime $Spin(4)$ symmetry is ``twisted'' by ({\it i.e.}\ tied to) a corresponding right-acting internal $Spin(4)_{int}$ transformation, $\Psi$ transforms adjointly, {\it as if} it were a polyform field: $x^{\mu}\to\Lambda^{\mu}_{\;\;\nu}x^{\nu}$, $\Psi\to U_{\Lambda}\Psi U_{\Lambda}^{\dagger}$.  This property is crucial, as it allows the theory to discretize nicely on a simplicial/cell complex, as we will explain in Sec.~\ref{Sec:The discrete theory}.
\end{enumerate}

Note that the left-acting $Spin(4)$ subgroup $(U_{\Lambda},1)$ and the diagonal (adjoint) $Spin(4)$ subgroup $(U_{\Lambda},U_{\Lambda})$ both involve the same spacetime transformation ($x^{\mu}\to\Lambda^{\mu}_{\;\;\nu}x^{\nu}$); so we can break a general element $(U_{\Lambda},V_{int})$ -- that is, a general transformation (\ref{KD_global_symmetry_spinor}) -- into a spacetime and an internal part in two ways: 
\begin{enumerate}
    \item either as the product of the left-acting spacetime transformation $(U_{\Lambda},1)$ and the internal transformation $(1,V_{int})$, using $(U_{\Lambda},V_{int})=(U_{\Lambda},1)(1,V_{int})$, 
    \item or as the product of the diagonal (adjoint) spacetime Lorentz transformation $(U_{\Lambda},U_{\Lambda})$ and an internal transformation $(1,\tilde{V}_{int}$), using $(U_{\Lambda},V_{int}) =(U_{\Lambda},U_{\Lambda})(1,\tilde{V}_{int})$ with $\tilde{V}_{int}\equiv U_{\Lambda}^{-1}V_{int}$.  
\end{enumerate}
Does this mean that there is an ambiguity about which of these subgroups -- $Spin(4)$ or $Spin(4)_{diag}$ -- represents the ``real'' spacetime Lorentz symmetry?  Not really: if we want to regard the symmetry group $Spin(4)\times Spin(4)_{int}$ as the Cartesian product of a spacetime Lorentz symmetry and an  internal symmetry (in keeping with the Coleman-Mandula theorem \cite{Coleman:1967ad}), so that the spacetime and internal symmetries commute, we must regard the left-acting $Spin(4)$ with elements $(U_{\Lambda},1)$ as the spacetime Lorentz group.

\subsection{Reduced Kahler-Dirac fermions}
\label{Sec:Reduced Kahler-Dirac fermions}

Just as one can introduce a chirality operator for Dirac spinors, and use it to split them into Weyl spinors, one can introduce a chirality operator for Kahler-Dirac fermions and use it to split them into ``reduced Kahler-Dirac fermions.''

\subsubsection{Chirality for Dirac and KD fermions}
\label{Sec:Chirality for Dirac and KD fermions}

On the vector space ${\cal H}_{{\rm D}}$ of Dirac spinors $\chi$, one defines the chirality operator
\begin{equation}
    \gamma^{5}=\gamma^{0}\gamma^{1}\gamma^{2}\gamma^{3}
\end{equation}
which anti-commutes with the Dirac operator $\slashed{\partial}$, and has eigenvalues $\pm1$.  An eigenvector of $\gamma^5$ is called a {\it Weyl spinor}.  In particular, an eigenvector with eigenvalue $+1$ is a ``positive-chirality'' or ``right-handed'' Weyl spinor $\chi_{+}$, and an eigenvector with eigenvalue $-1$ is a ``negative-chirality'' or ``left-handed'' Weyl spinor $\chi_{-}$, and we can split a Dirac spinor into its right- and left-handed parts:
\begin{equation}
  \chi=\chi_{+}+\chi_{-}\,\qquad(\gamma^{5}\chi_{\pm}=\pm\chi_{\pm}).
\end{equation}

Analogously, on the vector space ${\cal H}_{{\rm KD}}$ of KD fermions, one defines the KD chirality operator $\Gamma$, which acts on the polyform field $\Phi$ by flipping the sign of its odd-form components:
\begin{subequations}
  \begin{equation}
    \Gamma\Phi_{\mu_1\ldots\mu_p}=(-1)^{p}\Phi_{\mu_1\ldots\mu_p}
  \end{equation}
  or, equivalently, on the KD spinor $\Psi$ as follows:
  \begin{equation}
    \Gamma\Psi=\gamma^{5}\Psi\gamma^{5}.
  \end{equation}
\end{subequations}
Once again, $\Gamma$ anti-commutes with the KD operator $K=d-\delta$ (or equivalently with its KD spinor version $\slashed{\partial}$), and has eigenvalues $\pm1$.  In this case, an eigenvector of $\Gamma$ is called a {\it reduced KD fermion}.  In particular, an eigenvector with eigenvalue $+1$ is called an ``even'' reduced KD fermion (corresponding to a polyform $\Phi_{+}$ of purely even degree, or a KD spinor $\Psi_{+}$ that is $2\times2$ block-diagonal), and an eigenvector with eigenvalue $-1$ is an ``odd'' reduced KD fermion (corresponding to a polyform $\Phi_{-}$ of purely odd degree, or a KD spinor $\Psi_{-}$ that is $2\times2$ block-off-diagonal), and we can split any KD fermion into even and odd parts:
\begin{subequations}
    \begin{eqnarray}
        \Phi=\Phi_{+}+\;\!\Phi_{-}&\qquad&(\Gamma\Phi_{\pm}=\pm\Phi_{\pm}), \\
        \Psi=\Psi_{+}+\Psi_{-}&\qquad&(\Gamma\Psi_{\pm}=\pm\Psi_{\pm}).
    \end{eqnarray}
\end{subequations}

\subsubsection{The actions for Weyl and reduced KD fermions}
\label{Sec:The actions for Weyl and reduced KD fermions}

In the standard Euclidean Dirac action
\begin{equation}
    S_{D}=\int \bar{\chi}(\slashed{\partial}+m)\chi
\end{equation}
both parts of the Dirac spinor $\chi=\chi_{+}+\chi_{-}$ couple to both parts of the independent Dirac spinor $\bar{\chi}=\bar{\chi}_{+}+\bar{\chi}_{-}$; but in the massless case $m=0$, the action decomposes into two pieces, the right- and left-handed Weyl actions:
\begin{equation}
    S_{W}^{\pm}=\int \bar{\chi}_{\mp}\,\slashed{\partial}\,\chi_{\pm}
\end{equation}
each of which only describes half as many degrees of freedom and may be studied separately.

Similarly, in the KD action (\ref{KD_action_spinor}), both parts of the KD fermion $\Phi=\Phi_{+}+\Phi_{-}$ (or $\Psi=\Psi_{+}+\Psi_{-}$) couple to both parts of the independent KD fermion $\bar{\Phi}=\bar{\Phi}_{+}+\bar{\Phi}_{-}$ (or $\bar{\Psi}=\bar{\Psi}_{+}+\bar{\Psi}_{-}$); but in the massless case $m=0$, the action decomposes into two pieces -- the even and odd reduced KD actions, which may be written in polyform notation as 
\begin{subequations}
\label{S_KD_reduced}
\begin{equation} 
\label{S_KD_reduced_Phi}
    S_{KD}^{\pm}=(\bar{\Phi}_{\mp},K\Phi_{\pm}),
\end{equation}
or in KD spinor notation as
\begin{equation}
\label{S_KD_reduced_Psi}
    S_{KD}^{\pm}=\frac{1}{4}\int {\rm Tr}[\bar{\Psi}_{\mp}\,\slashed{\partial}\,\Psi_{\pm}],
\end{equation}
\end{subequations}
each of which only describes half as many degrees of freedom and may be considered separately.  This action still has the $Spin(4)\times Spin(4)_{int}$ symmetry described in Eqs.~(\ref{G_KD}, \ref{KD_global_symmetry_spinor}, \ref{U_Lambda_V_int}), with the same interpretation.

If we focus, without loss of generality, on $S_{KD}^{+}$, we can rewrite it in terms of a single {\it unreduced} KD fermion: either a single KD polyform $\varphi$
\begin{subequations}
\label{S_KD_reduced_symmetric}
\begin{equation}
  \label{S_KD_reduced_phi}
  S_{KD}^{+}=\frac{1}{2}(\varphi,K\varphi),
  \quad\varphi\equiv \Phi_{+}+\bar{\Phi}_{-}
\end{equation}
or in terms of a single KD spinor $\psi$
\begin{equation}
  \label{S_KD_reduced_psi}
  S_{KD}^{+}=\frac{1}{8}\int{\rm Tr}[\psi K\psi],
  \quad\psi\equiv \Psi_{+}+\bar{\Psi}_{-}.
\end{equation}
\end{subequations}
Note that, although the actions (\ref{S_KD_reduced_symmetric}) are written in terms of an unreduced KD fermion ($\varphi$ or $\psi$), they do {\it not} involve an independent field ($\bar{\varphi}$ or $\bar{\psi}$), so they still describe the same degrees of freedom as the reduced KD action 
(\ref{S_KD_reduced}), and half the degrees of freedom of the usual KD action (\ref{KD_action_polyform}, \ref{KD_action_spinor}).

\subsection{Plus gravity and gauge fields: from reduced Kahler-Dirac to Pati-Salam}
\label{Sec:Plus gravity and gauge field}

\subsubsection{Including gravity and local Lorentz invariance}

In the preceding discussion -- starting after Eq.~(\ref{KD_eq_polyform}) -- we restricted our attention to flat space and global symmetries.  Let us now generalize to curved spacetime.  

The polyform versions of the KD action  (\ref{KD_action_polyform}) or reduced KD action (\ref{S_KD_reduced_Phi}, \ref{S_KD_reduced_phi}) are automatically diffeomorphism invariant, and extend to curved spacetime immediately.  

However, as we saw in Sec.~\ref{Sec:Symmetry and Spin-Statistics}, it is the {\it spinor} version of the KD action (\ref{KD_action_spinor}) -- with the spacetime Lorentz group $Spin(4)$ acting on $\Psi$ purely from the left and an independent internal $Spin(4)_{int}$ acting on $\Psi$ purely from the right -- that is needed in order to make sense of the spin-statistics connection.  So it is this spinor formulation (with this symmetry) we must promote to include gravity and gauge fields.  

In particular, we must promote the left-acting $Spin(4)$ to the local Lorentz group, and the right-acting $Spin(4)_{int}$ to an internal gauge symmetry, so that, under restriction to the diagonal (twisted) subgroup $Spin(4)_{diag}\subset Spin(4)\times Spin(4)_{int}$, the spinor KD action still matches the curved-space polyform KD action, with $\Psi(x)$ transforming as 
$\Psi(x)\to U_{\Lambda}^{}(x)\Psi(x)U_{\Lambda}^{\dagger}(x)$, as it would if obtained from the polyform $\Phi(x)$ via the appropriate curved space substitution $dx^{\mu}\to\gamma^{\mu}= e^{\mu}_{a}\gamma^{a}$.  Here $e^{a}=e^{a}_{\mu}dx^{\mu}$ is the ``tetrad one form'' or ``soldering form'' which relates the flat metric $\delta_{ab}$ to the Riemannian metric $g_{\mu\nu}$ on ${\cal M}$ ({\it i.e.} $g_{\mu\nu}=e^{a}_{\mu}e^{b}_{\nu}\eta_{ab}$, where $ds^{2}=g_{\mu\nu}dx^{\mu}dx^{\nu}$ is the line element on ${\cal M}$), the frame field $e^{\mu}_{a}$ is its inverse ({\it i.e.}\ $e^{a}_{\mu}e^{\mu}_{b}=\delta^{a}_{b}$, $e^{a}_{\mu}e_{a}^{\nu}=\delta_{\mu}^{\nu}$), the $\gamma^{a}$'s (with Latin indices) are the flat-space Clifford generators (satisfying $\{\gamma^{a},\gamma^{b}\}=2\eta^{ab}$) and the $\gamma^{\mu}$'s (with Greek indices) are the corresponding curved-space Gamma matrices (satisfying $\{\gamma^{\mu},\gamma^{\nu}\}=2g^{\mu\nu}$).  

Thus, the flat-spacetime KD spinor action (\ref{KD_action_spinor}) is promoted to the curved-spacetime KD spinor action
\begin{equation}
  \label{KD_action_spinor_curved_space}
    S_{KD} = \frac{1}{4}\int d^{4}x \sqrt{g}\,{\rm Tr}[\bar{\Psi}(\slashed{D}+m)\Psi],
\end{equation}
where $\slashed{D}=\gamma^{\mu}D_{\mu}=e^{\mu}_{m}\gamma^{m}D_{\mu}$, $D_{\mu}$ is the covariant derivative
\begin{equation}
  \label{D_cov}
    D_{\mu}\Psi=\partial_{\mu}\Psi+\hat{\omega}_{\mu}\Psi
    -\Psi A_{\mu},
\end{equation}
where $A=A_{\mu}dx^{\mu}$ is the gauge field for the right-acting $Spin(4)_{int}$ gauge group, and $\hat{\omega}=\hat{\omega}_{\mu}dx^{\mu}=\hat{\omega}_{\mu}^{ab}\hat{t}_{ab}dx^{\mu}$, where $\omega^{ab}=\omega_{\mu}^{ab}dx^{\mu}$ is the usual $SO(4)$ spin connection for the local Lorentz group, and the $\hat{t}_{ab}=\frac{i}{4}[\gamma_a,\gamma_b]$ are the usual left-acting $4\times4$ Dirac spinor representation of the $Spin(4)$ generators.
The previous $Spin(4)\times Spin(4)_{int}$ global symmetry (\ref{KD_global_symmetry_spinor}) now becomes the $Spin(4)\times Spin(4)_{int}$ gauge symmetry
\begin{subequations}
  \label{KD_gauge_symmetry_spinor}
  \begin{eqnarray}
  e^{a}\to \Lambda^{a}_{\;\;b}e^{b},\;\;\;\!&
  \Psi\to U_{\!\Lambda}^{}\Psi,\;\,&\;\;
  \bar{\Psi}\to \bar{\Psi}U_{\Lambda}^{\dagger},
  \quad\;\,\hat{\omega}\to U_{\Lambda}\hat{\omega}U_{\Lambda}^{\dagger}
  -(d U_{\Lambda})U_{\Lambda}^{\dagger},\qquad
  \;A\to A\qquad\\
  e^{a}\to e^{a},\;\;\;\;\,\!\quad&
  \Psi\to \Psi V_{int}^{\dagger},&\;\;
  \bar{\Psi}\to V_{int}\bar{\Psi},
  \quad\!A\to V_{int} A V_{int}^{\dagger}-(dV_{int})V_{int}^{\dagger},\quad
  \hat{\omega}\to\hat{\omega}\qquad\quad
  \end{eqnarray}
\end{subequations}
where now $\Lambda(x)\in SO(4)$ is a spacetime-dependent Euclidean rotation, $U_{\Lambda}(x)\in Spin(4)=SU(2)_R\times SU(2)_L$ is the corresponding (left-acting) Dirac spinor representation of $\Lambda$, and $V_{int}(x)\in Spin(4)_{int}=SU(2)_{int}^{R}\times SU(2)_{int}^{L}$ is an independent (right-acting) internal rotation; and $U_{\Lambda}$ and $V_{int}$ decompose into $2\times2$ $SU(2)$ blocks as in Eq.~(\ref{U_Lambda_V_int}).
\begin{figure}[h]
    \centering
    \includegraphics[width=0.6\linewidth]{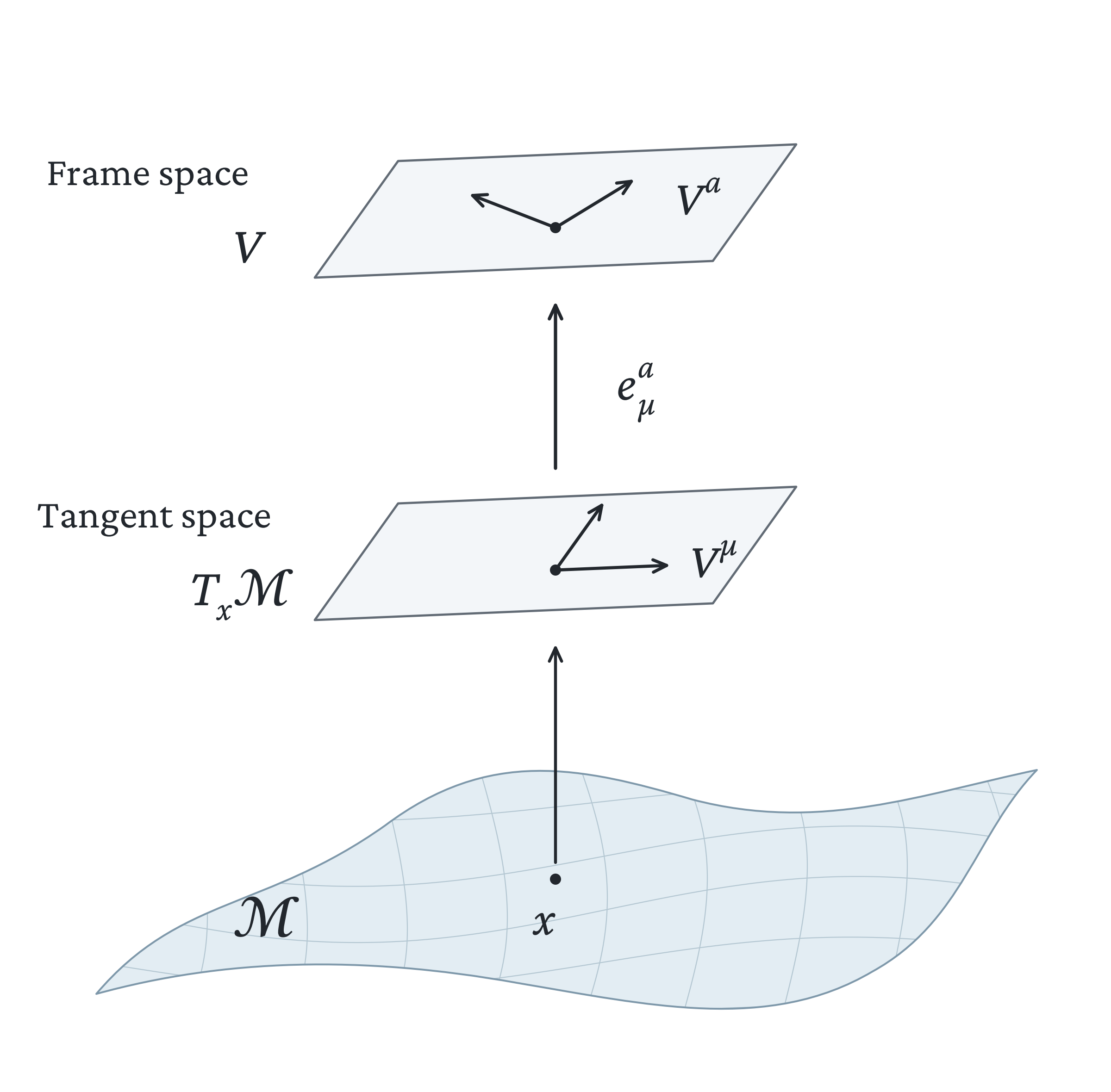}
    \caption{To describe spinors in curved spacetime ${\cal M}$ (with Euclidean signature), we consider the principal $SO(4)$ (or $Spin(4)$) bundle of orthonormal frames over ${\cal M}$, and the associated vector bundle $V$, which transforms in the vector representation of $SO(4)$.  The tetrad one-form $e^{a}=e_{\mu}^{a}dx^{\mu}$ may then be regarded as the soldering form which maps the 4D tangent bundle $T{\cal M}$ to the other 4D vector bundle $V$, as depicted in the figure.  When dealing with spinors in curved spacetime, one must distinguish between two distinct (and independent) gauge symmetries: the local Lorentz group (the gauge symmetry associated with this $SO(4)$ or $Spin(4)$ principal bundle), which acts locally over each point in spacetime (like an internal gauge symmetry), without mapping one spacetime point to another; and the diffeomorphism group (which maps one point in spacetime to another, and is the group of smooth maps of this type).}
    \label{fig:tetrad}
\end{figure}

As before, when the theory is massless ($m=0$), the action splits into two decoupled pieces, and we can obtain the corresponding reduced KD action $S_{KD}^{+}$ by restricting $\Psi$ and $\bar{\Psi}$ to the reduced KD spinors $\Psi_+$ and $\bar{\Psi}_{-}$ respectively, so that the action (\ref{KD_action_spinor_curved_space}) becomes
\begin{equation}
  \label{KD_action_spinor_reduced_curved_space}
    S_{KD} = \frac{1}{4}\int d^{4}x \sqrt{g}\,{\rm Tr}[\bar{\Psi}_{-}\slashed{D}\Psi_{+}],
\end{equation}
where the covariant derivative and symmetries are similarly given by making the replacements $\Psi\to\Psi_+$, $\bar{\Psi}\to\bar{\Psi}_{-}$ in Eqs.~(\ref{D_cov}, \ref{KD_gauge_symmetry_spinor}).

\subsubsection{The Witten anomaly requires an even number of copies $N$}

If we just have a {\it single} copy of the reduced KD fermions with action \eqref{KD_action_spinor_reduced_curved_space}, it is inconsistent, since both the $SU(2)_{int}^{R}$ and $SU(2)_{int}^{L}$ gauge groups have global Witten anomalies \cite{Witten:1982fp, Witten:2015aba}. The Witten anomaly arises from considering $SU(2)$ gauge transformations $g(x)$ in Euclidean spacetime that approach a common value as $|x|\to\infty$, so that $g(x)$ may be regarded as a map from compactified Euclidean spacetime $S^4$ to the $SU(2)$ group manifold $S^3$.  Such maps are classified by the fourth homotopy group of the three-sphere:
\begin{equation}
    \pi_{4}(S^3)\cong \mathbb{Z}_{2}.
\end{equation}
This tells us that there exist large gauge transformations $g(x)$ (not continuously deformable to the identity transformation).  

For a single Weyl fermion that transforms as a doublet under the $SU(2)$ gauge group (or, more generally, for an odd number of such doublets), the fermion path integral changes sign under such a gauge transformation ({\it i.e.}\ $Z[A_{g}]=-Z[A]$, where $A_g$ is the gauge-transformed version of the gauge field $A$).  Hence the path integral over $A$ vanishes and correlators are ill-defined.  Since a single reduced Kahler-Dirac fermion contains one $SU(2)_{int}^{L}$ doublet, and one $SU(2)_{int}^{R}$ doublet, this is a global (non-perturbative) gauge anomaly affecting both the $SU(2)_{int}^{L}$ and $SU(2)_{int}^{R}$ gauge groups, despite the fact that the corresponding perturbative (local) anomalies (measured by triangle diagrams) vanish for these groups.

To deal with this anomaly, instead consider $N$ copies of the reduced KD spinor action.  In other words, in the action (\ref{KD_action_spinor_reduced_curved_space}), we now take $\Psi_+$ and $\bar{\Psi}_-$ to also carry a copy index $j=1,\ldots N$ (so instead of being $4\times4$ matrices, $\Psi_+$ and $\bar{\Psi}_-$ are now $4\times4\times N$ tensors), and there is an implicit sum over $j$. To cancel the $SU(2)_{int}^{L}$ and $SU(2)_{int}^{R}$ Witten anomalies, we must take\footnote{See \cite{Dev:2026ddq} for a different model in which the cancellation of the Witten anomaly requires the addition of an even number of Weyl doublets, one of which is interpreted as the dark matter.}
\begin{equation}
    N={\rm even}.
\end{equation}

\subsubsection{Masslessness requires $N\geq4$}

To describe {\it massless} fermions, the theory should have an exact symmetry that forbids adding any bilinear mass term for the fermions to the action.  

Classically, the action (\ref{KD_action_spinor_reduced_curved_space}) has two different types of $U(1)$ chiral symmetry: ``ordinary chiral symmetry'' which acts on $\Psi_+$ as $\Psi_{+}\to{\rm e}^{i\alpha\gamma^{5}}\Psi_+$, and ``KD chiral symmetry'' which acts on $\Psi_{+}$ as $\Psi_{+}\to{\rm e}^{i\alpha\Gamma}\Psi_+$.  However, both of these $U(1)$'s are anomalous and (if there are $N$ copies of the reduced KD spinor) are broken down to $\mathbb{Z}_{N}$ (see Appendix \ref{App:Anomalies}).  For $N=2$, this remaining $\mathbb{Z}_{N}$ symmetry is not enough to forbid a bilinear mass term; but for $N>2$ it is.  

So far, we have treated the exact $\mathbb{Z}_{N}$ as a global symmetry, but in fact, one can gauge the $SU(N)$ symmetry that permutes the $N$ copies (and, for $N\geq3$, also forbids the mass term), and then the above $\mathbb{Z}_{N}$ can be reinterpreted as part of this gauge group.  

One can check that, for $N=2$, this $SU(2)$ symmetry is still not enough to forbid a mass term and, in fact, that there is {\it no} exact symmetry (gauged or global) that prohibits a mass term.  Thus, we see that, in order to cancel the Witten anomaly and forbid a bilinear mass term for the fermions, we must have
\begin{equation}
    N\geq 4.
\end{equation}



\subsubsection{From KD to the Pati-Salam or minimal left-right symmetric model}

This is already interesting: notice that $N=4$ copies of the reduced Kahler-Dirac theory have precisely the same number of degrees of freedom as a single generation of standard model fermions (including the right-handed neutrino): namely, $4\times 2=8$ right-handed Weyl spinors (the $N=4$ copies of the two right-handed Weyl spinors comprising the upper $2\times2$ diagonal block of $\Psi_+$) plus $4\times 2=8$ left-handed Weyl spinors (the $N=4$ copies of the two left-handed Weyl spinors comprising the lower $2\times2$ diagonal block of $\Psi_+$).  

In fact, the connection to a single generation of standard model fermions is even more striking:  

To see this, first note that, classically, the action for $N$ copies of the reduced KD spinor is invariant under a global $U(N)_R\times U(N)_L$ internal symmetry that mixes the $N$ copies; but if we write each $U(N)$ as $U(1)\times SU(N)$, the $U(1)$ factor is anomalous, so we are left with an exact global $SU(N)_R\times SU(N)_L$ mixing the $N$ copies.  

However, it is believed that for a theory to be consistent with quantum gravity, it should not have any exact global symmetries \cite{banks1988constraints, banks2011symmetries, Harlow:2018tng}.  If this conjecture is true, it suggests we should gauge a large enough subgroup of the $SU(N)_R\times SU(N)_L$ copy symmetry such that no additional anomaly-free global symmetry remains.

The {\it largest} subgroup of the copy symmetry that may be consistently gauged, while also forbidding a bilinear mass term for the fermions, is the diagonal subgroup $SU(N)_V\subset SU(N)_R\times SU(N)_L$.  Strikingly, for $N=4$, this action is then precisely the Euclidean action for one generation of standard-model fermions in the famous Pati-Salam extension of the standard model in which the leptons are regarded as the ``fourth color'' of quarks \cite{Pati:1974yy, Baez:2009dj}.  The symmetry of the theory is precisely the Pati-Salam gauge group, 
\begin{equation}
  \label{G_PS}
    G_{PS}=Spin(4)\times SU(4)_{int}\times SU(2)_{int}^{R}\times SU(2)_{int}^{L},
\end{equation}
and the reduced KD spinors transform under this group in precisely the same representation as a single generation of Pati-Salam fermions -- {\it i.e.} in the representation
\begin{equation}
\begin{array}{c|c|c|c|c}
      & Spin(4) & SU(4)_{int} & SU(2)_{int}^{R} & SU(2)_{int}^{L} \\
      \hline
      \psi_{R} & {\bf 2} & {\bf 4} & {\bf 2} & {\bf 1} \\
      \hline
      \psi_{L} & \bar{{\bf 2}} & {\bf 4} & {\bf 1} & {\bf 2}
\end{array}
\end{equation}
or, in other notation, in the representation
\begin{equation}
  \psi_{R}\oplus\psi_{L}=({\bf 2},{\bf 4},{\bf 2},{\bf 1})\oplus(\bar{{\bf 2}},{\bf 4},{\bf 1},{\bf 2}).   
\end{equation}
In this case, the theory indeed has no exact global symmetry, in agreement with the quantum gravity conjecture.

Alternatively, if we stick to the minimal number of copies $N=4$, instead of gauging the {\it largest} subgroup of the copy symmetry that protects the masselessness of the theory -- {\it i.e.} $SU(4)_{int}$ -- we could instead gauge the {\it next} largest symmetry with this property -- namely the subgroup $SU(3)_{C}\times U(1)_{B-L}\subset SU(4)_{int}$.  The gauge symmetry of the theory is then precisely that of the minimal left-right-symmetric extension of the standard model,
\begin{equation}
  \label{G_LR}
    G_{LR}=Spin(4)\times SU(3)_{C}\times  SU(2)_{int}^{R}\times SU(2)_{int}^{L}\times U(1)_{B-L},
\end{equation}
and the reduced KD spinors transform under this group in precisely the same representation as a single generation of standard model fermions in this left-right-symmetric extension -- {\it i.e.} in the representation
\begin{equation}
\begin{array}{c|c|c|c|c|c}
      & Spin(4) & SU(3)_{C} & SU(2)_{int}^{R} & SU(2)_{int}^{L} & U(1)_{B-L} \\
      \hline
      q_{R} & {\bf 2} & {\bf 3} & {\bf 2} & {\bf 1} & 1/3\\
      \hline
      q_{L} & \bar{{\bf 2}} & {\bf 3} & {\bf 1} & {\bf 2} & 1/3 \\
      \hline
      \ell_{R} & {\bf 2} & {\bf 1} & {\bf 2} & {\bf 1} & -1 \\
      \hline
      \ell_{L} & \bar{{\bf 2}} & {\bf 1} & {\bf 1} & {\bf 2} & -1 
\end{array}
\end{equation}
or, in other notation, in the representation
\begin{equation}
  q_{R}\oplus q_{L}\oplus \ell_R\oplus \ell_L=({\bf 2},{\bf 3},{\bf 2},{\bf 1},1/3)\oplus(\bar{{\bf 2}},{\bf 3},{\bf 1},{\bf 2},1/3)\oplus({\bf 2},{\bf 1},{\bf 2},{\bf 1},-1)\oplus(\bar{{\bf 2}},{\bf 1},{\bf 1},{\bf 2},-1).   
\end{equation}
In this case, the theory again has no exact global symmetry, in agreement with the quantum gravity conjecture.

\subsubsection{Recap}

To recap: to describe massless chiral fermions in a geometrically-natural way, while respecting spin-statistics and reflection positivity, we were led to consider a reduced KD spinor.  Then, to cancel the Witten anomaly and also forbid bilinear mass terms for the fermions (to protect the masslessness of the theory), we had to consider at least $N=4$ copies of this reduced KD spinor.  Strikingly, $N=4$ reduced KD spinors have the same number of fermions as a single generation of standard model fermions; and if we gauge as much of the theory's symmetry as we can (while protecting its masslessness), we obtain precisely the action for a single generation of fermions in the Pati-Salam model, a well-known unified extension of the standard model.  A second consistent possibility is to gauge the next-largest group, in which case we obtain the action for a single generation of fermions in the minimal left-right-symmetric model.  In both cases, the resulting theory has no exact global symmetries, in keeping with the above-mentioned conjecture about quantum gravity.\footnote{One might wonder how this story extends if we consider three generations of standard model fermions. After all, in the minimal standard model (with no right-handed neutrino), if all three $3\times3$ Yukawa matrices were zero (or if they were all proportional to the $3\times3$ identity matrix), the theory would have an additional $SU(3)^5$ exact global symmetry; so the quantum-gravity-has-no-exact-global-symmetries conjecture would imply that each of the three Yukawa matrices must have three {\it distinct} eigenvalues (in agreement with observations) to kill this unwanted global symmetry.  Although our discussion so far has not included scalar fields or Yukawa couplings, a similar conclusion would apply to the standard-model extension considered herein, if we included more than one generation.}  We take this as evidence that this line of thought may be on the right track, and proceed in the next section to derive the geometrically-natural discretization of the resulting theory.

\section{The discrete theory}
\label{Sec:The discrete theory}

In this section, we describe the scheme for discretizing the continuum theory introduced in the previous section.

We start by briefly reviewing the necessary parts of the formalism developed by topologists for discretizing manifolds, and differential forms on those manifolds, in such a way that the topological properties of the manifolds ({\it e.g.}\ their homology and cohomology), and the key features of the differential and integral calculus on those manifolds ({\it e.g.}\ Stokes' Theorem, and the fact that $d$ satisfies the graded Leibniz rule and $d^2=0$) are preserved exactly.  This is the formalism of simplicial or cell complexes and their duals, chain and co-chain complexes.  (In brief, an $n$-dimensional manifold ${\cal M}$ is replaced by an $n$-dimensional cell complex and its associated chain complex, while the differential forms on ${\cal M}$ are replaced by co-chains.)  For a more in-depth introduction, see {\it e.g.}\ \cite{desbrun2005discreteexteriorcalculus, Sen:2000ez, farr2010numerical, Nakahara:2003nw}.

\subsection{Cell complexes, simplicial complexes, chain complexes, homology groups}

To discretize a continuous $n$-dimensional manifold ${\cal M}$, we replace it by a corresponding discrete structure called an $n$-dimensional {\it cell complex} ${\cal C}$.  In three dimensions, we can informally picture this cell complex as a kind of soap-foam filling the manifold, dividing it into $3$-dimensional cells (the bubbles), bounded by $2$-dimensional cells (the bubble walls), which are then bounded by $1$-dimensional cells (the edges where these walls meet), which are in turn bounded by $0$-dimensional cells (the vertices where these edges meet).  More generally, an $n$-dimensional cell complex ${\cal C}$ consists of oriented $p$-cells with $p=0,\ldots,n$.

Let $c_{p,i}$ denote the $i$th $p$-cell in the cell complex, and let ${\cal C}_{p}$ denote the set of all such $p$-cells.  A $p$-chain $\alpha_{p}$ is a formal integer linear combination of $p$-cells, $\alpha_{p}=\sum_{i}k_{i}c_{p,i}$, where $k_i\in\mathbb{Z}$. The integer linear combination of two $p$-chains is another $p$-chain, so we can think of the set $C_{p}$ of $p$-chains as a ``vector space over $\mathbb{Z}$" (or, more correctly, a module over $\mathbb{Z}$, since $\mathbb{Z}$ is a ring, not a field).

The connectivity of the cellular complex is encoded by the incidence function $I(c_{p,i},c_{p+1,j})$ which is equal to $+1$ if $c_{p,i}$ is in the boundary of $c_{p+1,j}$ with the correct orientation, $-1$ if it is in the boundary of $c_{p+1,j}$ with the opposite orientation, and $0$ otherwise. In other words, the boundary of the $(p+1)$-cell $c_{p+1,j}$ is the $p$-chain:
\begin{equation}
  \partial c_{p+1,j}=\sum_{i}I(c_{p,i},c_{p+1,j})c_{p,i}.
\end{equation}
The boundary operator $\partial$ extends linearly to a map from $(p+1)$-chains to $p$-chains -- so it acts on the $(p+1)$-chain $\sum_{j}k_{j}c_{p+1,j}$ as:
\begin{equation}
    \partial(\sum_j k_j c_{p+1,j})
    =\sum_{i,j}k_{j}I(c_{p,i},c_{p+1,j})c_{p,i}.
\end{equation}
Moreover, the boundary operator satisfies $\partial^{2}=0$, or equivalently,
\begin{equation}
    \sum_{j}I(c_{p-1,i},c_{p,j})I(c_{p,j},c_{p+1,k})=0.
\end{equation}

\begin{figure}[h]
    \centering
    \includegraphics[width=1\linewidth]{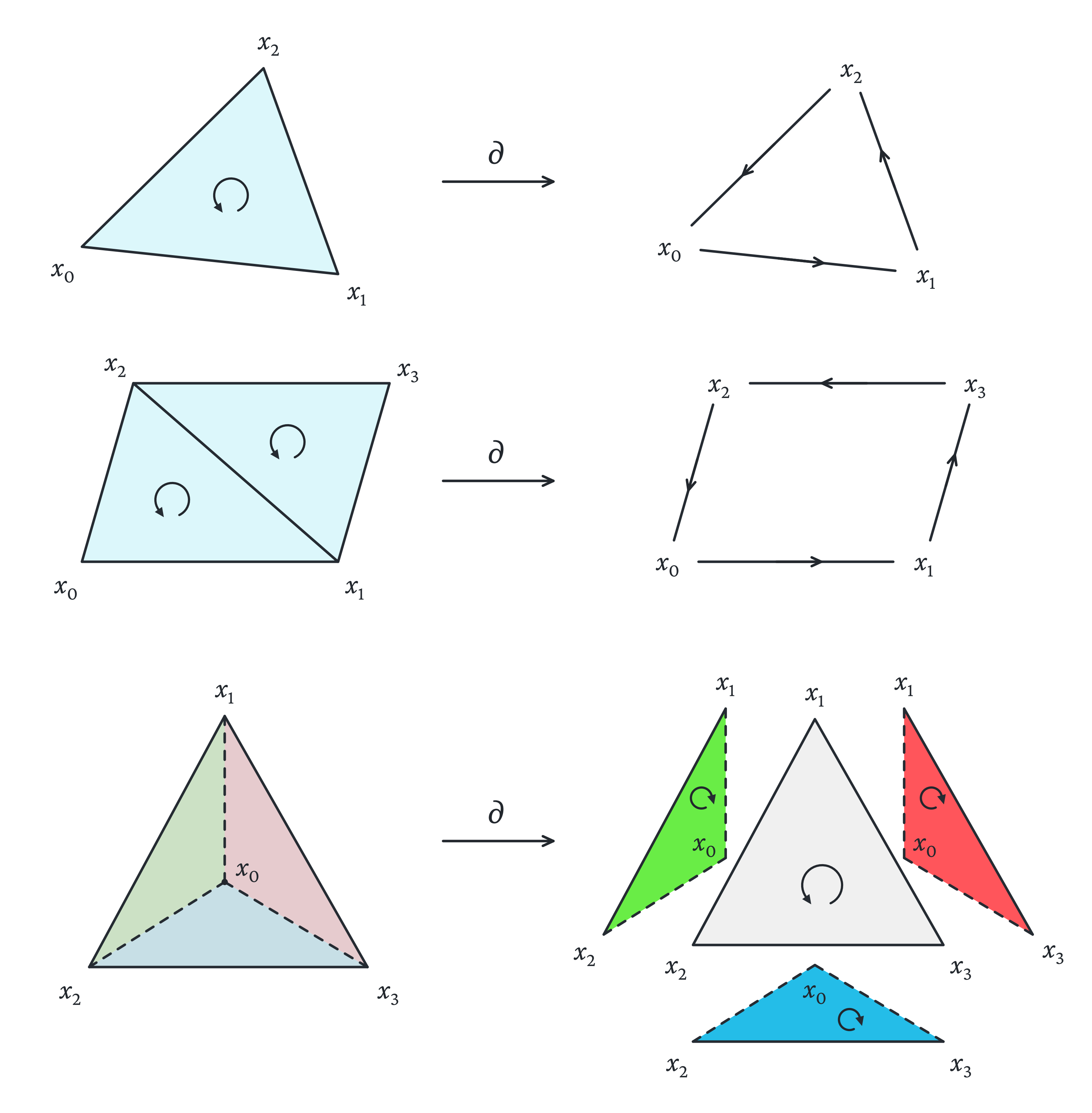}
    \caption{Top row: the 2-simplex $\{x_0,x_1,x_2\}$ (left) and its boundary 
    $\partial\{x_0,x_1,x_2\}=\{x_0,x_1\}+\{x_1,x_2\}+\{x_2,x_0\}$ (right).  Middle row: A pair of 2-simplices glued together, $P=\{x_0,x_1,x_2\}-\{x_1,x_2,x_3\}$, and their boundary $\partial P=\{x_0,x_1\}+\{x_1,x_3\}+\{x_3,x_2\}+\{x_2,x_0\}$. Bottom row: the 3-simplex $\{x_0,x_1,x_2,x_3\}$ (left) and its boundary $\partial\{x_0,x_1,x_2,x_3\}=\{x_1,x_2,x_3\}-\{x_0,x_2,x_3\}+\{x_0,x_1,x_3\}-\{x_0,x_1,x_2\}$ (right).}
    \label{fig:Simplex}
\end{figure}

One particularly important type of cell complex is a {\it simplicial} complex -- {\it i.e.}\ a cell complex in which every $p$-cell is a $p$-simplex (for all $p$).  Simplicial complexes are important because they have a particularly simple, explicit, combinatorial description, and every smooth manifold ${\cal M}$ may be ``triangulated'' by simplices \cite{Cairns:1935, Whitehead:1940, Cairns:1961}.  An oriented $p$-simplex $s_p$ may be abstractly described by the ordered list of its $p+1$ vertices $s_p=\{x_0,x_1,\ldots,x_p\}$, so the zero-simplex $s_0=\{x_0\}$ is the point at $x_0$, the one-simplex $s_1=\{x_0,x_1\}$ is the oriented line segment from $x_0$ to $x_1$; the two-simplex $s_2=\{x_0,x_1,x_2\}$ is the oriented triangle with vertices $x_0$, $x_1$, $x_2$, etc.; and simplices are considered equivalent if they differ by an even permutation ({\it e.g.} $\{x_0,x_1,x_2\}=\{x_1,x_2,x_0\}$) or equivalent up to orientation if they differ by an odd permutation ({\it e.g.} $\{x_0,x_1,x_2\}=-\{x_1,x_0,x_2\}$); see Fig.~\ref{fig:Simplex}.
In such a complex, the boundary operator may then be given explicitly by $\partial\{x_0,x_1,\ldots,x_p\}=\sum_{i}(-1)^{i}\{x_0,\ldots,|x_i|,\ldots,x_p\}$, where the notation $\{x_0,\ldots,|x_i|,\ldots,x_p\}$ denotes $\{x_0,\ldots,x_{i-1},x_{i+1},\ldots x_p\}$ ({\it e.g.}\ triangle $\{x_0,x_1,x_2\}$ has boundary $\partial\{x_0,x_1,x_2\}=\{x_1,x_2\}+\{x_2,x_0\}+\{x_0,x_1\}$).  From this rule, one can infer the incidence function $I[c_p,c_{p-1}]$ for a simplicial complex, and check it satisfies $\partial^{2}=0$.  

The sequence of modules 
\begin{equation}
  C_{d}\xrightarrow{\partial}C_{d-1}\xrightarrow{\partial}\ldots\xrightarrow{\partial} C_{1}\xrightarrow{\partial} C_{0}
\end{equation}
form the {\it chain complex} $(C_{\bigcdot},\partial)$.  A $p$-chain $\alpha_{p}=\sum_{i}k_{i}c_{p,i}\in C_{p}$ is a {\it $p$-cycle} if $\partial\alpha_{p}=0$, and a {\it $p$-boundary} if $\alpha_{p}=\partial\alpha_{p+1}$ for some $\alpha_{p+1}\in C_{p+1}$.  Since $\partial^{2}=0$, every $p$-boundary is a $p$-cycle, but the converse is not true, and the $p$th (simplicial) homology group $H_{p}({\cal M})$, defined as the group of $p$-cycles modulo $p$-boundaries, is a topological invariant of ${\cal M}$.

\subsection{The dual cell complex and proto-simplices}

\begin{figure}
    \centering
    \includegraphics[width=1\linewidth]{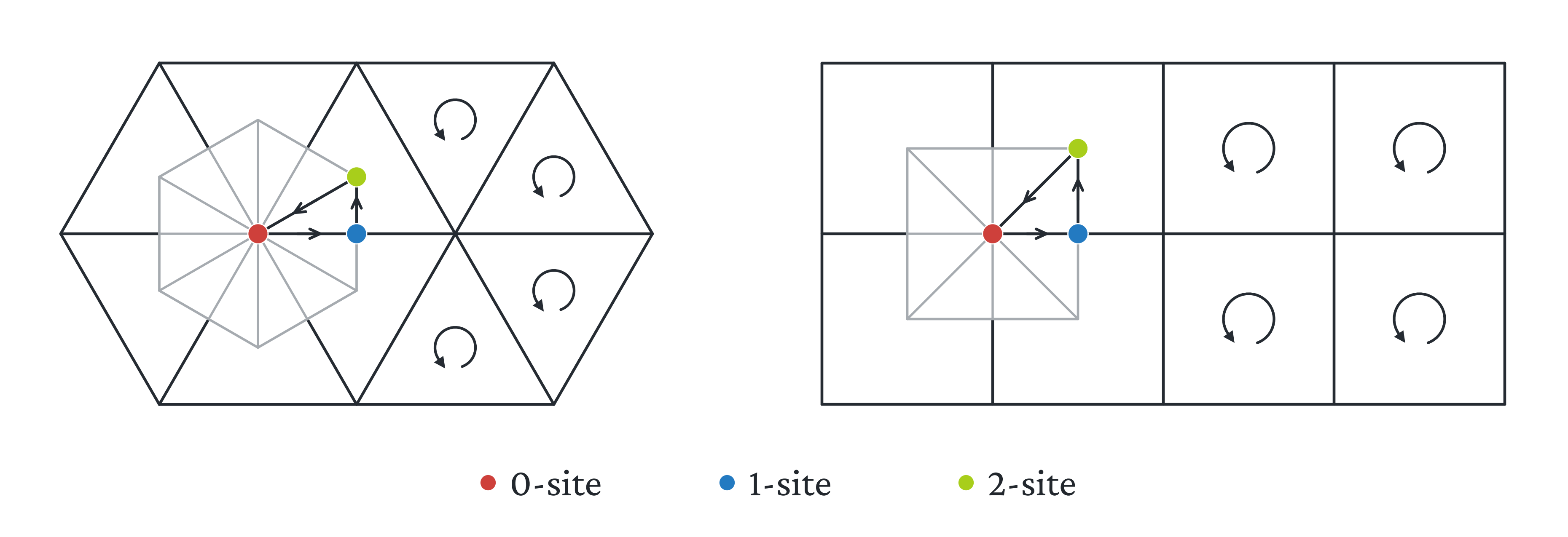}
    \caption{Left: a simplicial complex ${\cal C}$, with some of its $p$-sites labelled, and one of its proto-simplices (outlined in bold).  We also show the one (hexagonal) 2-cell (or face) $\star c_0\in\star{\cal C}$ dual to a given 0-cell (vertex) $c_0\in{\cal C}$, obtained by gluing together all the proto-simplices touching $c_0$.  Right: the same, but for a cell complex with square 2-cells.}
    \label{fig:cell_complex_and_dual}
\end{figure}

The cell complex ${\cal C}$ has a dual cell complex $\star {\cal C}$, which may be constructed as follows. First, let us return to the general $d$-dimensional cell complex ${\cal C}$.  Let $\hat{c}_{p,i}$ denote the midpoint of the $i$th $p$-cell $c_{p,i}$. We refer to such a point as a $p$-site (see Fig.~\ref{fig:cell_complex_and_dual}).

Starting from any $p$-site $\hat{c}_{p}$, we can construct two types of associated simplices:
\begin{enumerate}
    \item a $p$-simplex $\{\hat{c}_{p},\hat{c}_{p-1},\ldots,\hat{c}_{0}\}$ (which we will call a {\it proto-simplex}) consisting of $\hat{c}_{p}$ (the midpoint of the $p$-cell $c_{p}$), $\hat{c}_{p-1}$ (the midpoint of a $(p-1)$-cell $c_{p-1}$ in the boundary of $c_{p}$), $\hat{c}_{p-2}$ (the midpoint of a $(p-2)$-cell $c_{p-2}$ in the boundary of $c_{p-1}$), etc.; and
    \item an $(n-p)$-simplex $\{\hat{c}_{p},\hat{c}_{p+1},\ldots,\hat{c}_{n}\}$ (which we will call a {\it dual proto-simplex}) consisting of $\hat{c}_{p}$ (the midpoint of the $p$-cell $c_{p}$), $\hat{c}_{p+1}$ (the midpoint of a $(p+1)$-cell $c_{p+1}$ whose boundary contains $c_{p}$), $\hat{c}_{p+2}$ (the midpoint of a $(p+2)$-cell $c_{p+2}$ whose boundary contains $c_{p+1}$), etc.;
\end{enumerate}

On the one hand, by gluing together all the (properly oriented) proto-simplices associated with the $p$-site $\hat{c}_{p,i}$, we obtain the original $p$-cell $c_{p,i}$ (or, stated another way, we can decompose each $p$-cell $c_{p,i}\in {\cal C}_{p}$ into its constituent $p$-dimensional proto-simplices).

On the other hand, by gluing together all (properly oriented) dual proto-simplices associated with the $p$-site $\hat{c}_{p,i}$, we obtain the dual to $c_{p,i}$, denoted $\star c_{p,i}$, which is an $(n-p)$-cell in another cell complex, called the dual cell complex $\star{\cal C}$.  

(Note that, unlike the other terms introduced in this section, the terms ``proto-simplex'' and ``dual-proto-simplex" introduced here are not standard.  We introduce them to emphasize that a proto-simplex is not a cell in ${\cal C}$ or $\star{\cal C}$; rather, a cell in ${\cal C}$ or $\star{\cal C}$ decomposes into multiple proto-simplices, a point that will be important below.)

Just as we obtained $\star\,{\cal C}$ by dualizing ${\cal C}$, we can (re)obtain ${\cal C}$ by dualizing $\star\,{\cal C}$.  In particular, we have $\star \star c_{p,i}= c_{p,i}$, and hence $\star\star{\cal C}={\cal C}$.  The cell complexes ${\cal C}$ and $\star\,{\cal C}$ are dual in the sense that the $p$-sites of one are the $(d-p)$-sites of the other, the fundamental simplices of one are the dual fundamental simplices of the other, and the incidence function $\star\,I$ of the cell complex $\star\,{\cal C}$ is related to the incidence function $I$ of the cell complex ${\cal C}$ by the duality relation
\begin{equation}
    \star I(\star c_{p+1},\star c_{p})=I(c_{p},c_{p+1}).
\end{equation}
Just as we defined chains on the cell complex ${\cal C}$, we can also define chains on the dual complex $\star\,{\cal C}$.

\subsection{Cochain complexes and cohomology}

The discrete version of a real or complex differential $p$-form is a real or complex $p$-{\it cochain}.  More generally, let us review the idea of a $\mathbb{K}$-valued $p$-cochain (so that the notion of an ordinary real or complex cochain may be recovered by taking $\mathbb{K}=\mathbb{R}$ or $\mathbb{C}$, respectively).  For starters, we can think of a $\mathbb{K}$-valued $p$-cochain $\omega_{p}$ as a function $\omega_{p}(c_p)$ which takes a value (in $\mathbb{K}$) on each $p$-cell $c_{p}$; and we can think of this value as corresponding to the integral of the $p$-form $\omega_{p}$ over the $p$-cell $c_{p}$: $\omega_{p}(c_{p})=\int_{c_{p}}\omega_{p}\in \mathbb{K}$.  Then we can linearly extend this function from $p$-cells to $p$-chains, $\omega_{p}(\sum_{i}k_{i}c_{p,i}) =\sum_{i}k_{i}\omega_{p}(c_{p,i})$, so the set $C^{p}$ of $p$-cochains forms the dual space to the set $C_{p}$ of $p$-chains (in the sense that $C^{p}$ is the set of $\mathbb{Z}$-linear maps from $C_{p}$ to $\mathbb{K}$).

Equivalently, we can define a bilinear {\it pairing} $[[\,\underline{\;\;}\,,\,\underline{\;\;}\,]]: C^{p}\times C_{p}\to\mathbb{K}$, which maps a $p$-cochain $\omega_{p}\in C^{p}$ and a $p$-chain $\alpha_{p}\in C_{p}$ to $\mathbb{K}$, \textit{i.e.}, $[[\omega_{p},\alpha_{p}]]\equiv\omega_{p}(\alpha_{p})\in\mathbb{K}$.

We then define the {\it coboundary operator} $d$ (the discrete version of the exterior derivative operator) as the adjoint of the boundary operator $\partial$ with respect to this pairing.  That is, $d\omega_{p}$ is a $(p+1)$-cochain, defined as
\begin{eqnarray}
    [[d\omega_{p},c_{p+1}]]&\equiv&[[\omega_{p},\partial c_{p+1}]] \nonumber \\
    &=&\sum_{i}\omega_p(c_{p,i})I(c_{p,i},c_{p+1}).\qquad
\end{eqnarray}
In other words, the value of the $(p+1)$ form $d\omega_{p}$, integrated over the $(p+1)$-cell $c_{p+1}$, is equal to the integral of $\omega_{p}$ over all the $p$-cells $c_{p,i}$ in the boundary of $c_{p+1}$ (with proper orientation) -- {\it i.e.}\ Stokes' Theorem remains true on the cell complex.  It then follows from $\partial^{2}=0$ that $d^{2}=0$.

The sequence of vector spaces
\begin{equation}
  C^{0}\xrightarrow{d}C^{1}\xrightarrow{d}\ldots
  \xrightarrow{d}C^{d-1}\xrightarrow{d}C^{d}
\end{equation}
form the {\it cochain complex} $(C^{\bigcdot},d)$.  A $p$-cochain $\omega_{p}\in C^{p}$ is called {\it closed} if $d\omega_{p}=0$, and {\it exact} if $\omega_{p}=d\omega_{p-1}$ for some $(p-1)$-cochain $\omega_{p-1}$.  Since $d^{2}=0$, every exact $p$-cochain is closed, but the converse is not necessarily true, and the $p$th (simplicial) cohomology group $H^{p}({\cal M})$, defined as the group of closed $p$-cochains modulo exact $p$-cochains, is another topological invariant of ${\cal M}$ (and if ${\cal M}$ is closed and orientable, the homology and cohomology groups are related by Poincar\'{e} duality: $H^p({\cal M})\cong H_{n-p}({\cal M})$).

\subsection{Hodge star, inner product, co-differential}

Just as we defined cochains on ${\cal C}$ (as $\mathbb{Z}$-linear maps from chains on ${\cal C}$ to $\mathbb{K}$), we can define cochains on $\star\,{\cal C}$ (as $\mathbb{Z}$-linear maps from chains on $\star\,{\cal C}$ to $\mathbb{K}$).

Given a $p$-cochain $\omega_{p}$ on ${\cal C}$, we define its {\it Hodge dual} $\star\omega_{p}$ by
\begin{equation}
  \label{discrete_Hodge_star}
    \star\omega_{p}(\star c_{p})=\frac{|\star c_p|}{|c_p|}\omega_{p}(c_{p}),
\end{equation}
where $|c_p|$ denotes the $p$-dimensional volume of $c_p$ and $|\star c_p|$ denotes the $(n-p)$-dimensional volume of $\star c_p$.  Note that $\star\omega_{p}$ is an $(n-p)$-cochain on $\star\,{\cal C}$.

On a manifold ${\cal M}$, we can use the Hodge $\star$ to define a skew-linear inner product between the two $p$-forms $\omega_{p}$ and $\omega_{p}'$ as $\langle \omega_{p}, \omega_{p}'\rangle=\int_{{\cal M}}\star\,\omega_{p}^{\ast}\wedge \omega_{p}'$. On a corresponding cell complex ${\cal C}$, the discrete analogue of the global (Hodge) inner product between two $p$-cochains $\omega_{p}$ and $\omega_{p}'$ becomes 
\begin{eqnarray}
    \langle \omega_{p},\omega_{p}'\rangle
    &=&\sum_{i}\star\omega_{p}^{\ast}(\star c_{p,i})\omega_{p}'(c_{p,i}) \nonumber\\
    &=&\sum_{i}\frac{|\star c_{p,i}|}{|c_{p,i}|}\omega_{p}^{\ast}(c_{p,i})\omega_{p}'(c_{p,i}).
\end{eqnarray}

As in the continuum case, for formulating the Euclidean-signature fermion action, it is natural to introduce a symmetric {\it bi-linear} form $(\;,\;)$:
\begin{equation}
  \label{bilinear_form_polyform}
  (\omega,\omega')=\langle\omega^{\ast},\omega'\rangle
  =\sum_{i}\frac{|\star c_{p,i}|}{|c_{p,i}|}\omega_{p}(c_{p,i})\omega_{p}'(c_{p,i})\,,
\end{equation}
which is complex-linear in both its arguments.

The Hodge $\star$ also lets us define the {\it codifferential}:
\begin{equation}
    \delta\equiv\star\,d \star.
\end{equation}
On a smooth manifold, this operator is the divergence operator on forms, and maps the $p$-form $\omega_{p}$ to the $(p-1)$-form $\delta \omega_{p}$.  On a discrete cell complex ${\cal C}$, the previous definitions imply that it maps the $(p+1)$-cochain $\omega_{p+1}$ to the $p$-cochain:
\begin{equation}
  \delta\omega_{p+1}(c_{p})=\sum_{i}I(c_{p},c_{p+1,i})\omega_{p+1}(c_{p+1,i}).
\end{equation}
(The volume weights $|\star c_{p,i}|/|c_{p,i}|$ included in \ref{discrete_Hodge_star} should also appear in the preceding equation; but here and below we will absorbed these (and the corresponding signs $I(c_p,c_{p+1})$) into the meta-link variable $e$ -- the discrete version of the tetrad field -- introduced below.) Just as $d$ was the adjoint to $\partial$ with respect to the bilinear pairing of $p$-chains and $p$-cochains, $[[d\omega_{p},\alpha_{p+1}]]=[[\omega_{p},\partial\alpha_{p+1}]]$, similarly $\delta$ is the adjoint of $\bar{\partial}\equiv\star\partial\star$ with respect to this same bilinear pairing, $[[\delta\omega_{p},\alpha_{p-1}]]=[[\omega_{p},\bar{\partial}\alpha_{p-1}]]$.  Alternatively, $\delta$ is the adjoint of $d$ with respect to the Hodge inner product on forms, $\langle \delta \omega_{p+1},\omega_{p}'\rangle=\langle\omega_{p+1},d\omega_{p}'\rangle$.  It follows from $\partial^{2}=0$ or from $d^{2}=0$ that $\delta^{2}=0$.

\subsection{The discrete Kahler-Dirac spinor action}
\label{Sec: The discrete Kahler-Dirac spinor action}

Having laid out the ingredients, let us now apply them to the discretization scheme.

For starters, we see we can write the discrete version of the polyform version of the reduced KD action (\ref{S_KD_reduced_Phi}) in the form
\begin{subequations}
\label{Discrete_action_polyform}
\begin{eqnarray}
    \!\!\!\!S_{KD}^{+}&=&(\bar{\Phi},K\Phi)=(\bar{\Phi},(d-\delta)\Phi) \\
    \!\!\!\!&=&\!\sum_{p=0}^{4}\!\sum_{i,j}[\bar{\Phi}_{p}(c_{p,i})I(c_{p,i},c_{p+1,j})\Phi_{p+1}(c_{p+1,j})
    \nonumber\\
    \!\!\!\!&&\qquad\,-\Phi_{p}(c_{p,i})I(c_{p,i},c_{p+1,j})\bar{\Phi}_{p+1}(c_{p+1,j})],
\end{eqnarray}
\end{subequations}
where $\Phi_{p}$ denotes the $p$-form/$p$-cochain part of $\Phi$ (which is only non-zero for even $p$, since $\Phi$ is an even polyform/cochain), and $\bar{\Phi}_{p}$ denotes the $p$-form/$p$-cochain part of $\bar{\Phi}$ (which is only non-zero for odd $p$, since $\bar{\Phi}$ is an odd polyform/cochain).\footnote{Note that in this section, for notational simplicity, we will drop the $+$ and $-$ subscripts from $\Phi_{+}$ and $\bar{\Phi}_{-}$, or $\Psi{+}$ and $\Psi_{-}$, which we previously used in Secs.~\ref{Sec:Reduced Kahler-Dirac fermions} and \ref{Sec:Plus gravity and gauge field} to indicate that these fields were restricted to even forms (``$+$'') or odd forms (``$-$''), respectively.}  Recall that the $0$-forms/$0$-cochains live on the $0$-sites ({\it i.e.} the vertices in the original lattice or cell complex ${\cal C}$), the $1$-forms/$1$-cochains live on the $1$-sites ({\it i.e.}\ the edges of the original lattice or cell complex ${\cal C}$), the $2$-forms/$2$-cochains live on the $2$-sites ({\it i.e.}\ the faces of the original lattice or cell complex ${\cal C}$), etc.  Note that we also sum over $N=4$ copies of this reduced KD action, as explained in Sec.~\ref{Sec:Plus gravity and gauge field}, but this sum is not shown explicitly.

But, as we saw in Section \ref{Sec:Symmetry and Spin-Statistics}, the polyform action (\ref{S_KD_reduced_Phi}) is not the one we really want, since it doesn't satisfy reflection positivity and the spin-statistics theorem, even in the flat-space/free case.\footnote{Another possibility -- and a possible way around the Nielsen-Ninomiya theorem -- is to give up reflection positivity, as in \cite{Craig:2026gjm, Witten:2026ezr, Lu:2026vqh}.}  Instead, we want the spinor version of this action, (\ref{KD_action_spinor_reduced_curved_space}), obtained by replacing the $p$-form $\Phi_{p}=\Phi_{p,\mu_1,\ldots\mu_p}dx^{\mu_1}\wedge\ldots\wedge dx_{\mu_p}$ by the corresponding $4\times4$ ``KD spinor $p$-form'' $\Psi_{p}=\Phi_{p,\mu_1,\ldots,\mu_p}\gamma^{[\mu_1}\ldots\gamma^{\mu_{p}]}$, obtained via the substitution $dx^{\mu_1}\wedge\ldots\wedge dx^{\mu_p}\to \gamma^{[\mu_1}\ldots\gamma^{\mu_p]}=e^{\mu_1}_{a_1}\ldots e^{\mu_p}_{a_p}\gamma^{[a_1}\ldots\gamma^{a_p]}$.  

Correspondingly, in our discretization scheme, we  promote the $p$-cochain $\Phi_{+,p}$ living on the $p$-cell $c_{p,i}$ (or its midpoint, the $p$-site $\hat{c}_{p,i}$) to the ``KD spinor $p$-cochain'' 
\begin{equation}
    \Psi_{p}=\Psi_{p,\mu_1\ldots\mu_p}\gamma^{[\mu_1}\ldots\gamma^{\mu_p]}=\Psi_{p,\mu_1\ldots\mu_p}e^{\mu_1}_{a_1}\ldots e^{\mu_p}_{a_p}\gamma^{[a_1}\ldots\gamma^{a_p]}
\end{equation} 
living on the same $p$-site; or, more correctly to the KD spinor co-chain 
\begin{equation}
    \Psi_{p}(c_{p})=\Phi_{p}(c_{p})\gamma_{p}(c_{p})
\end{equation}
where $\gamma_{p}$ is a particular ``Clifford $p$-form'' (or ``Clifford $p$-vector'') -- i.e. a linear combination of matrices of the form $\gamma^{[a_1}\ldots\gamma^{a_p]}$ -- determined by the cell $c_p$'s tangent plane. Note that there is still a single (Grassmann) number living at each $p$-site $c_{p}$.

\begin{figure}[h]
    \centering
    \includegraphics[width=0.7\linewidth]{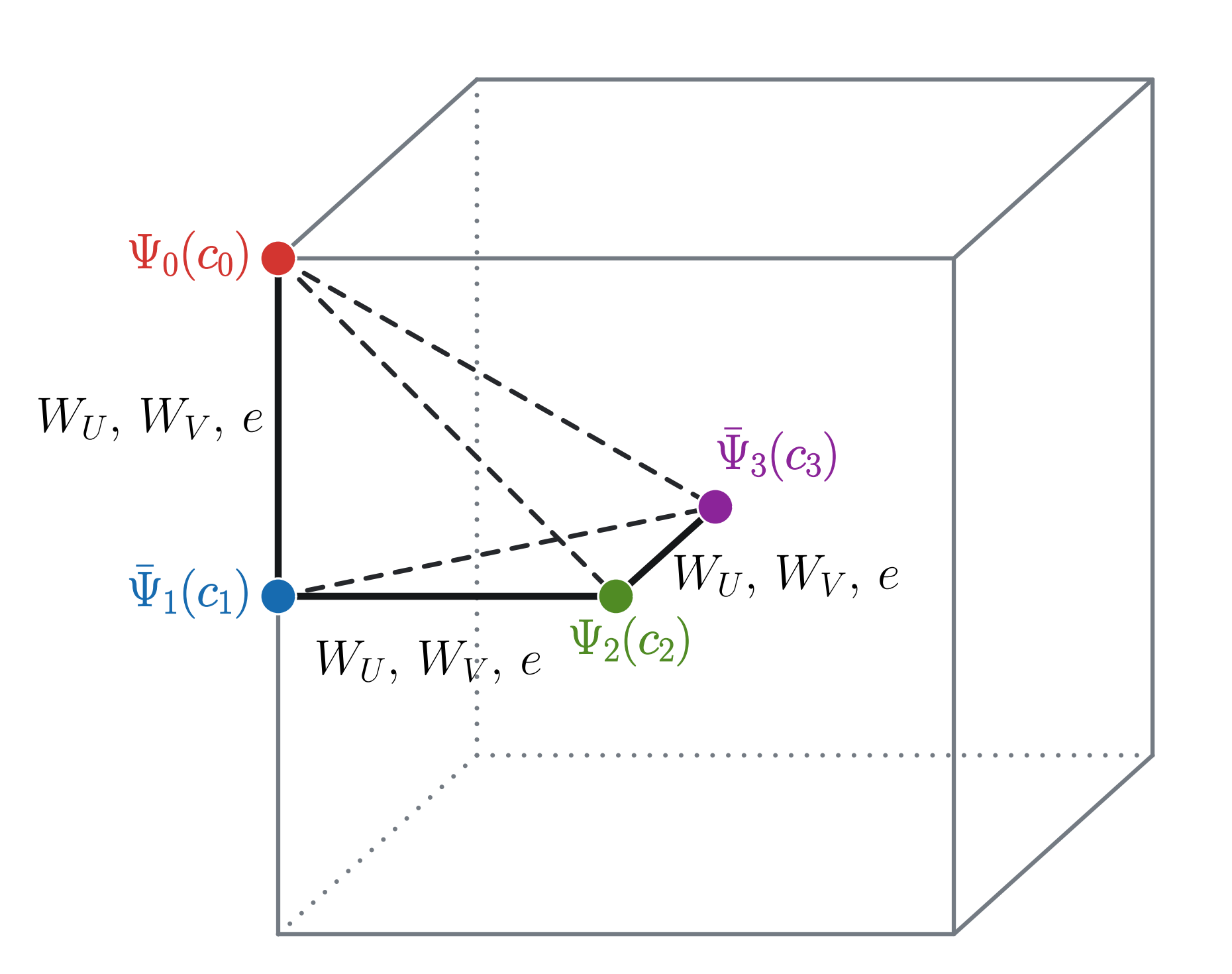}
    \caption{This shows a single proto-simplex in the cell-complex.
    The parts of the even and odd KD spinors, $\Psi$ and $\bar{\Psi}$, live at the different vertices of the proto-simplex, with the $p$-cochain part $\Psi_{p}$ living on the $p$-site $\hat{c}_p$ (so the parts of the even KD spinor $\Psi$ live on the even $p$-sites, and the parts of the odd KD spinor $\bar{\Psi}$ live at the odd $p$-sites).  And the gauge link variables $W(c_{p,i},c_{p+1,j})$ live on the ``meta-links'' connecting a $p$-site $\hat{c}_{p,i}$ to a neighboring $(p+1)$-site $\hat{c}_{p+1,j}$.}
    \label{fig:3D-protocell}
\end{figure}

Recall that, after making this promotion, the action (\ref{KD_action_spinor_reduced_curved_space}) is not only diffeomorphism invariant, but also invariant under the gauge group (\ref{G_PS}) $G_{PS}=Spin(4)\times SU(2)_{int}^{L}\times SU(2)_{int}^{R}\times SU(4)_{int}$, where $U\in Spin(4)$ will denote an element of the local Lorentz group, which acts on the $4\times4$ spinor $\Psi$ from the left, and $SU(2)_{int}^{R}\times SU(2)_{int}^{L}\times SU(4)_{int}$ is the usual internal Pati-Salam gauge group, which acts on $\Psi$ from the right.\footnote{Or, as explained in Sec.~\ref{Sec:Plus gravity and gauge field}, we could instead have the minimal left-right-symmetric gauge group (\ref{G_LR}) $G_{LR}=Spin(4)\times SU(3)_{C}\times SU(2)_{int}^{L}\times SU(2)_{int}^{R}\times U(1)_{B-L}\subset G_{PS}$.}  Therefore, in the discrete case, as in ordinary Wilsonian lattice gauge theory, we must add an appropriate $G_{PS}$-valued (or $G_{LR}$-valued) gauge field or ``gauge link variable''  $W(c_{p,i},c_{p+1,j})$ on the ``meta-link'' connecting the $p$-site $\hat{c}_{p,i}$ to the $(p+1)$-site $\hat{c}_{p+1,j}$, for each meta-link such that $I(c_{p,i},c_{p+1,j})$ is non-zero ({\it i.e.}\ such that the $p$-cell $c_{p,i}$ lies in the boundary of the $(p+1)$-cell $c_{p+1,j}$); or, in more detail, a meta-link variable $W_{U}$ (the spin connection) corresponding to the left-action of $U\in Spin(4)$ on $\Psi$, and a meta-link variable $W_{V}$ (the internal gauge connection) corresponding to the right-action of $V\in SU(2)_R\times SU(2)_L\times SU(4)$ on $\Psi$.  And, as we saw in Sec.~(\ref{Sec:Plus gravity and gauge field}), when coupling a spinor to gravity, we need not only the spin connection one-form $\omega$ but also the tetrad one-form $e^{a}$, so each meta-link will also carry a variable corresponding to the tetrad or, more correctly, its Clifford-valued contraction $e=e_a\gamma^{a}$ -- see Fig.~\ref{fig:3D-protocell}.

The polyform action (\ref{Discrete_action_polyform}) thus becomes
\begin{equation}
  \label{Discrete_action_spinor}
  S_{KD}^{+}=\sum_{p=0}^{d-1}\sum_{i,j}(A_{i,j}+\bar{A}_{i,j})
\end{equation}
where the sum is over all pairs $i,j$ such that $I(c_{p,i},c_{p+1,j})$ is non-zero and
\begin{subequations}
  \label{A_Abar}
    \begin{eqnarray}
        A_{ij}&=&{\rm Tr}[\bar{\Psi}_{p}(c_{p,i})e(c_{p,i},c_{p+1,j})W_{U}(c_{p,i},c_{p+1,j}) \Psi_{p+1}(c_{p+1,j})W_{U}(c_{p+1,j},c_{p,i})] \\
        \bar{A}_{ij}&=&{\rm Tr}[e(c_{p,i},c_{p+1,j})\Psi_{p}(c_{p,i})W_{U}(c_{p,i},c_{p+1,j}) \bar{\Psi}_{p+1}(c_{p+1,j})W_{U}(c_{p+1,j},c_{p,i})
        ],\qquad
    \end{eqnarray}
\end{subequations}
and where the signs $I(c_{p,i},c_{p+1,j})$ have been absorbed into the definitions of $A_{ij}$ and $\bar{A}_{ij}$: an explicit check on a flat hypercubic lattice with $W=1$ and $e$ fixed shows that these signs are indeed correct to reproduce the spinor version of the discretized Kahler-Dirac operator $K=d-\delta\to\slashed{\partial}$.

Here the link variable $W_{U}$ is $2\times2$ block-diagonal, with each block in $SU(2)$, $e$ is $2\times2$ block-off-diagonal, hermitian, and lives in the subspace spanned by real linear combinations of the four gamma matrices $\gamma^{a}$, while $\Psi_p$ and $\bar{\Psi}_{p}$ are Clifford $p$-forms -- {\it i.e.}\ linear combinations of the $p$-form Clifford matrices $\gamma^{[a_1}\ldots\gamma^{a_p]}$ (for some fixed $p$). Also note that since $\Psi_p$ is only non-zero for $p$ even, and $\bar{\Psi}_p$ is only non-zero for $p$ odd, it follows that in Eqs.~(\ref{Discrete_action_spinor}, \ref{A_Abar}), $A_{ij}$ is only non-zero for $p$ odd, and $\bar{A}_{ij}$ is only non-zero for $p$ even.

Now, in the spinor context, the polyform local Lorentz symmetry  corresponds to choosing an independent element $U\in Spin(4)$ at each $p$-site $\hat{c}_{p,j}$ in the cell complex ${\cal C}$ (we are ignoring the $SU(4)$ symmetry that permutes the 4 copies for the moment), and then transforming the corresponding link variables as 
\begin{subequations}
  \label{Discrete_action_sym}
  \begin{eqnarray}
  \Psi_{p}(c_{p,i})&\to& U(c_{p,i})\Psi_{p}(c_{p,i})U(c_{p,i})^{\dagger} \\
  \bar{\Psi}_{p}(c_{p,i})&\to& U(c_{p,i})\bar{\Psi}_{p}(c_{p,i})U(c_{p,i})^{\dagger} \\  
  W_{U}(c_{p,i},c_{q,j})&\to&U(c_{p,i}) W_{U}(c_{p,i},c_{q,j}) U(c_{q,j})^{\dagger} \\
  e(c_{p,i},c_{p+1,j})&\to&U(c_{p,i})
  e(c_{p,i},c_{p+1,j})U(c_{p,i})^{\dagger} 
  \end{eqnarray}
\end{subequations}
with $W_{U}(c_{p,i},c_{q,j})=W_{U}(c_{q,j},c_{p,i})^{\dagger}$.

One can check that the action (\ref{Discrete_action_spinor}) is invariant under this transformation.\footnote{Note that, in expression (\ref{A_Abar}) for $A_{ij}$, we have written $e(c_p,c_{p+1})$ in between the $p$-site variable $\bar{\Psi}_{p}(c_p)$ and the link variable $W_{u}(c_{p},c_{p+1})$, so that under a gauge transformation, $e$ is acted on adjointly by $U(c_p)$,   and appears to live at the ``$c_p$'' end of its corresponding link.  Why is it at this end?  In fact, this is just a convention: we could define a new variable $\tilde{e}(c_{p},c_{p+1})=W_{U}(c_{p},c_{p+1})^{\dagger}e(c_{p},c_{p+1})W_{U}(c_{p},c_{p+1})$, so that $A_{ij}$ is rewritten in the form
$A_{ij}={\rm Tr}[\bar{\Psi}_{p}(c_{p})W_{U}(c_{p},c_{p+1})\tilde{e}(c_{p},c_{p+1}) \Psi_{p+1}(c_{p+1})W_{U}(c_{p+1},c_{p})]$, and under a gauge transformation, $\tilde{e}$ now is acted on adjointly by $U(c_{p+1})$ and now appears to live at the $c_{p+1}$ end of its link, so that we have effectively parallel transported $e$ from one end of the link to $\tilde{e}$ at the other end.  Similarly, we could parallel transport $e$ to the {\it middle} of its link, which is the most natural place to think of it living, from a geometrical standpoint, but we have transported it to one end because it makes the expressions for $A_{ij}$ and $\bar{A}_{ij}$ simpler, and makes the number of independent local Lorentz transformations which must be chosen smaller (so we only need to choose them at the meta-link endpoints -- the $p$-sites -- and not also at the meta-link midpoints).}

Now let us generalize this to the action of interest, where $\Psi$ transforms differently from the left and the right:
\begin{equation}
  \label{Discrete_action_spinor_generalized}
  S_{KD}^{+}=\sum_{p=0}^{d-1}\sum_{i,j}(A_{i,j}+\bar{A}_{i,j})
\end{equation}
where again the sum is over all pairs $i,j$ such that $I(c_{p,i},c_{p+1,j})$ is non-zero and now
\begin{subequations}
  \label{A_Abar_generalized}
    \begin{eqnarray}
        A_{ij}&=&{\rm Tr}[\bar{\Psi}_{p}(c_{p,i})e(c_{p,i},c_{p+1,j})W_{U}(c_{p,i},c_{p+1,j}) \Psi_{p+1}(c_{p+1,j})W_{V}(c_{p+1,j},c_{p,i})] \\
        \bar{A}_{ij}&=&{\rm Tr}[e(c_{p,i},c_{p+1,j})\Psi_{p}(c_{p,i})W_{V}(c_{p,i},c_{p+1,j}) \bar{\Psi}_{p+1}(c_{p+1,j})W_{U}(c_{p+1,j},c_{p,i})
        ].\qquad
    \end{eqnarray}
\end{subequations}
Now the link variables $W_{U}$ and $W_{V}$ are both $2\times2$ block-diagonal, with each block in $SU(2)$, $e$ is $2\times2$ block-off-diagonal, hermitian, and lives in the subspace spanned by real linear combinations of the four gamma matrices $\gamma^{a}$, and now, a gauge transformation corresponds to choosing an independent element $(U,V)$ with $U\in Spin(4)$ and $V\in SU(2)_R\times SU(2)_L\times SU(4)$ at each $p$-site $\hat{c}_{p,i}$ in the cell complex ${\cal C}$, and then transforming the corresponding link variables as 
\begin{subequations}
  \label{Discrete_action_sym_generalized}
  \begin{eqnarray}
  \Psi_{p}(c_{p,i})&\to& U(c_{p,i})\Psi_{p}(c_{p,i})V(c_{p,i})^{\dagger} \\
  \bar{\Psi}_{p}(c_{p,i})&\to& V(c_{p,i})\bar{\Psi}_{p}(c_{p,i})U(c_{p,i})^{\dagger} \\  
  W_{U}(c_{p,i},c_{q,j})&\to&U(c_{p,i}) W_{U}(c_{p,i},c_{q,j}) U(c_{q,j})^{\dagger} \\
  W_{V}(c_{p,i},c_{q,j})&\to&V(c_{p,i}) W_{V}(c_{p,i},c_{q,j}) V(c_{q,j})^{\dagger} \\
  e(c_{p,i},c_{p+1,j})&\to&U(c_{p,i})
  e(c_{p,i},c_{p+1,j})U(c_{p,i})^{\dagger} 
  \end{eqnarray}
\end{subequations}
with $W_{U}(c_{p,i},c_{q,j})=W_{U}(c_{q,j},c_{p,i})^{\dagger}$.

Notice that, if we adopt this generalized transformation, we can no longer assume that the field $\Psi_p$ (or $\bar{\Psi}_p$) at the $p$-site $c_p$ is a Clifford $p$-form, since the transformation (\ref{Discrete_action_sym_generalized}) does not preserve this property:  that is, even if the field at the $p$-site $c_p$ is {\it initially} a linear combination of the $p$-form Clifford matrices $\gamma^{[a_1}\ldots\gamma^{a_p]}$ (for fixed $p$), after the generalized transformation (\ref{Discrete_action_sym_generalized}), it will no longer be expressible as such a linear combination.

We can fix this problem as follows. First note the following change of variables.  Let the Grassmann-valued matrix $\Psi_{p}(c_p)$ be the product of two new matrices $\chi_{p}(c_{p})$ and $\alpha(c_p)$ living at the same site (where $\chi_p$ is also Grassmann-valued, and $\alpha$ is $c$-number-valued).  Similarly, let $\bar{\Psi}_{p}(c_{p,i})$ be the product of two new matrices $\bar{\alpha}(c_{p,i})$ and $\bar{\chi}_{p}(c_{p,i})$:
\begin{subequations}
  \begin{eqnarray}
    \Psi_{p}(c_{p,i})&=&\chi_{p}(c_{p,i})\alpha(c_{p,i}), \\
    \bar{\Psi}_{p}(c_{p,i})&=&\bar{\alpha}(c_{p,i})\bar{\chi}_{p}(c_{p,i}). 
  \end{eqnarray}
\end{subequations}
Then if these new variables $\{\alpha, \bar{\alpha},\chi_{p},\bar{\chi}_{p}\}$ transform as
\begin{subequations}
  \begin{eqnarray}
  \alpha(c_{p,i})&\to& U(c_{p,i})\alpha(c_{p,i})V(c_{p,i})^{\dagger} \\
  \bar{\alpha}(c_{p,i})&\to&V(c_{p,i})\bar{\alpha}(c_{p,i})U(c_{p,i})^{\dagger} \\
  \chi_{p}(c_{p,i})&\to& U(c_{p,i})\chi(c_{p,i})U(c_{p,i})^{\dagger} \\
  \bar{\chi}_{p}(c_{p,i})&\to&U(c_{p,i})\bar{\chi}(c_{p,i})U(c_{p,i})^{\dagger}
\end{eqnarray}
\end{subequations}
they recover the transformation laws (\ref{Discrete_action_sym_generalized}) for $\Psi_{p}$ and $\bar{\Psi}_{p}$.  Next we can re-absorb the new variables $\alpha$ and $\bar{\alpha}$ into the following redefinition of the link variable $W_{V}$:
\begin{equation}
    \widetilde{W}_{U}(c_{p+1,j},c_{p,i})\equiv
    \alpha(c_{p+1,j})W_{V}(c_{p+1,j},c_{p,i})\bar{\alpha}(c_{p,i}).
\end{equation}
Then, in the generalized ($U,V$-type) form of the action (\ref{Discrete_action_spinor_generalized}), $A_{ij}$ and $\bar{A}_{ij}$ reduce to 
\begin{subequations}
  \label{chi_formulation}
    \begin{eqnarray}
        A_{ij}&=&{\rm Tr}[\bar{\chi}_{p}(c_{p,i})\gamma(c_{p,i},c_{p+1,j})W_{U}(c_{p,i},c_{p+1,j}) \chi_{p+1}(c_{p+1,j})\widetilde{W}_{U}(c_{p+1,j},c_{p,i})] \\
        \bar{A}_{ij}&=&{\rm Tr}[\gamma(c_{p,i},c_{p+1,j})\chi_{p}(c_{p,i})\widetilde{W}_{U}(c_{p,i},c_{p+1,j}) \bar{\chi}_{p+1}(c_{p+1,j})W_{U}(c_{p+1,j},c_{p,i})
        ]\qquad
    \end{eqnarray}
\end{subequations}
where these variables transform as
\begin{subequations}
  \label{Discrete_action_sym}
  \begin{eqnarray}
  \chi_{p}(c_{p,i})&\to& U(c_{p,i})\chi_{p}(c_{p,i})U(c_{p,i})^{\dagger} \\
  \bar{\chi}_{p}(c_{p,i})&\to& U(c_{p,i})\bar{\chi}_{p}(c_{p,i})U(c_{p,i})^{\dagger} \\  
  \gamma(c_{p,i},c_{p+1,j})&\to&U(c_{p,i})
  \gamma(c_{p,i},c_{p+1,j})U(c_{p,i})^{\dagger} \\
  W_{U}(c_{p,i},c_{q,j})&\to&U(c_{p,i}) W_{U}(c_{p,i},c_{q,j}) U(c_{q,j})^{\dagger} \\
  \widetilde{W}_{U}(c_{p,i},c_{q,j})&\to&U(c_{p,i})\widetilde{W}_{U}(c_{p,i},c_{q,j}) U(c_{q,j})^{\dagger}. 
  \end{eqnarray}
\end{subequations}
\begin{figure}[h]
    \centering
    \includegraphics[width=0.7\linewidth]{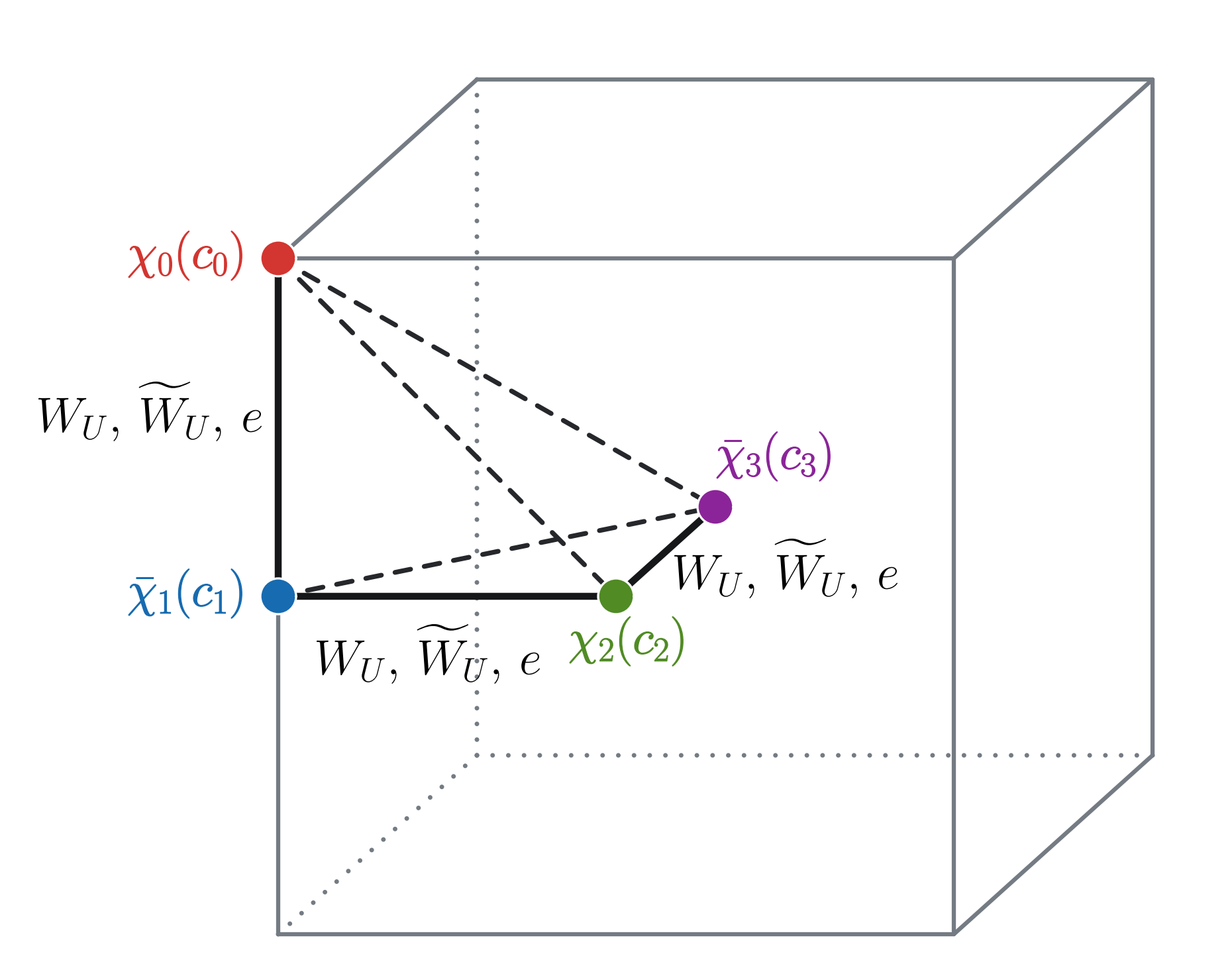}
    \caption{Another image of a single proto-simplex in the cell-complex. The spinor $\Psi_p = \chi_p\alpha$ is now replaced with the polyform field $\chi_p$ and the connection $W_V$ for internal $SU(2)_L\times SU(2)_R$ symmetry is replaced by $\widetilde{W}_U$.}
    \label{fig:3D-protocell1}
\end{figure}
In other words, after this change of variables, we can recognize the action as being identical to the original (purely $U$-type) action (\ref{Discrete_action_spinor}), and with precisely the same transformation laws, but just with the renamings $W_{U}(c_{p+1,j},c_{p,i})\to\widetilde{W}_{U}(c_{p+1,j},c_{p,i})$ (for the links going ``down'' from $p+1$ to $p$-sites, if we ignore the $SU(4)$ part of $\widetilde{W}_{U}$) and $\Psi_p\to\chi_p$, $\bar{\Psi}_{p}\to\bar{\chi}_p$ for the variables living on the $p$-sites, and without the further condition $W_{U}(c_{p,i},c_{q,j})=W_{U}(c_{q,j},c_{p,i})^{\dagger}$ (or, in other words, $W_{U}(c_{p,i},c_{q,j})=\widetilde{W}_{U}(c_{q,j},c_{p,i})^{\dagger}$) yet imposed on the $Spin(4)\times Spin(4)_{int}$ part of the gauge link variables.     

But now, unlike the original Grassmann-valued variables $\Psi_p$, $\bar{\Psi}_p$ in the original $U,V$ action (\ref{A_Abar_generalized}), the new Grassmann-valued variables $\chi_p$, $\bar{\chi}_p$ transform in a way that is compatible with choosing them to be Clifford $p$-forms.  In other words, although taking the original $\Psi_p$ and $\bar{\Psi}_p$ in the $U,V$ action  (\ref{Discrete_action_spinor_generalized}) to be Clifford $p$-forms was not consistent with their gauge transformation properties, we can rewrite the theory in terms of the new variables $\chi_p$ and $\bar{\chi}_p$ living at the same $p$-site which we {\it can} consistently choose to be Clifford $p$-form variables (see Fig.~\ref{fig:3D-protocell1}). 

Thus, we see that the theory admits a geometrically-natural discretization with no doublers, using the previously discussed discretization techniques for $p$-forms.  In fact, if we impose the further restriction $W_{U}(c_{p,i},c_{q,j})=\widetilde{W}_{U}(c_{q,j},c_{p,i})^{\dagger}$ (where we are referring here just to the $Spin(4)$ and $SU(2)_R\times SU(2)_L$ parts of these link variables, and suppressing the $SU(4)$ part for notational convenience), we see that the theory becomes equivalent to the earlier theory (\ref{Discrete_action_spinor}, \ref{A_Abar}), and to the original polyform theory (\ref{Discrete_action_polyform}).  

However, even if we don't impose this condition, so we treat the gauge variables $U\in Spin(4)$ and $V\in SU(2)_R\times SU(2)_L\times SU(4)$ as independent gauge transformations, and the $Spin(4)$ link variable $W_{U}(c_p,c_{p+1})$ as independent of the $SU(2)_R\times SU(2)_L$ part of the link variable $\widetilde{W}_{V}(c_{p},c_{p+1})$, we still have a geometrically natural discretization with no fermion doubling.  However, there is a catch: in the $\chi$ formulation of the action (\ref{chi_formulation}), we see that all of the variables in the action only transform under $U$, and are inert under $V$ -- or, more correctly, they feel the $SU(4)$ part of $V$, but only feel the $SU(2)_R\times SU(2)_L$ part of $V$ that is locked to $U$ as in the twisted/polyform theory.  This is a consequence of the Nielsen-Ninomiya theorem: we have found a discretization without fermion doubling, but the consequence is that the chiral part of the gauge group has decoupled from the fermions in this discretization.

\section{Discussion}
\label{Sec:Discussion}

In this paper, we have taken the perspective that the difficulties associated with discretizing fermions -- particularly chiral fermions -- are not just technical problems to be overcome by technical tricks, but may suggest that we are missing something fundamental about their geometric meaning.  

Inspired by previous suggestions of Catterall and collaborators \cite{Butt:2021brl,Catterall:2023nww,Catterall:2024jps,Catterall:2025vrx}, we have given a new line of argument clarifying and strengthening the point that, in order to describe (and discretize) massless chiral fermions in a way that is both physically consistent and geometrically natural, we need at least four reduced KD fermions, in their spinor formulation.  Strikingly, this has the same field content (16 Weyl fermions) as a single generation of standard model fermions (including the right-handed neutrino); and, moreover, these fermions are inherently acted on by the Pati-Salam gauge symmetry $G_{PS}=Spin(4)\times SU(4)_{int}\times SU(2)_{int}^{R}\times SU(2)_{int}^{L}$,\footnote{or another consistent possibility is the minimal left-right-symmetric gauge symmetry $G_{LR}=Spin(4)\times SU(3)_{int}\times SU(2)_{int}^{R}\times SU(2)_{int}^{L}\times U(1)_{B-L}$}
and transform under this symmetry precisely as a single generation of fermions should.

This seems like it may be an important clue about why the standard model has the structure that it does.

Based on these observations, we have suggested a new geometrically-natural discretization scheme for the Pati-Salam (or minimal left-right-symmetric) model which, on the one hand, takes advantage of the underlying connection to differential forms, but on the other hand exactly preserves the full $G_{PS}$ (or $G_{LR}$) gauge symmetry acting on-site (formally, via a compensator field; see Sec. 3.5).  This gives an interesting new geometric picture for {\it how} the various ingredients of the standard model fit together in spacetime, as briefly summarized in Figs.~\ref{fig:3D-protocell} and \ref{fig:3D-protocell1}.

Let us end with a few remarks:
\begin{enumerate}
    \item How does this all relate to the standard model itself?  
    
    In Sec.~\ref{Sec:Plus gravity and gauge field}, we saw that the four reduced KD spinors naturally transform under either the Pati-Salam gauge group $G_{PS}$ (\ref{G_PS}) or its minimal left-right-symmetric subgroup $G_{LR}\subset G_{PS}$ (\ref{G_LR}).  In both cases, we saw that the theory has a polyform interpretation (under the twisted action of the local Lorentz group), and no exact global symmetries (in keeping with the quantum gravity no-global-symmetries conjecture).
    
    However, if we instead only gauge the standard model gauge group 
    \begin{equation}
      G_{SM}={\rm Spin}(4)\times SU(3)_{C}\times SU(2)_L\times U(1)_{Y}
    \end{equation}
    we lose the polyform interpretation (which requires the full $SU(2)_{int}^R$ gauge group) and we also have an exact global $U(1)_{B-L}$ symmetry (in conflict with the quantum gravity no-global-symmetries conjecture).

    These two reasons both suggest that the Euclidean action for the KD spinor theory wants a left-right-symmetric gauge group ($G_{PS}$ or $G_{LR}$).  How can we get from here to the {\it Lorentzian} world with left-right-{\it asymmetric} gauge group $G_{SM}$ that we observe?
    
    One possibility is that the left-right-symmetric gauge group ($G_{PS}$ or $G_{LR}$) breaks down to the standard model gauge group $G_{SM}$ by an ordinary Higgs mechanism.  This is of course the standard approach in particle theory, when considering the Pati-Salam or minimal left-right-symmetric extensions of the standard model: typically one adds the necessary Higgs fields by hand.

    In the preceding sections, we have only considered fermion fields and their couplings to gauge fields and gravity.  Our discussion so far has not yet included any scalar fields.  One could always add some Higgs fields by hand, as is typically done in the context of phenomenology, but it is natural to hope for a deeper (and more geometric) understanding of their origin as well.  It is also natural to hope that their inclusion might in some way help resolve the remaining puzzle about retaining chirality in the discretized theory (the Nielsen-Ninomiya puzzle) that we encountered in Sec.~\ref{Sec: The discrete Kahler-Dirac spinor action}.

    In this regard, it is interesting to note that, as part of the switch from $\Psi,\bar{\Psi}$ to $\chi,\bar{\chi}$ -- which was necessary to make sense of the discrete theory in Sec.~\ref{Sec: The discrete Kahler-Dirac spinor action} -- we had to introduce the frame field $\alpha$ (a Stueckelberg or compensator field).  This formulation revealed that, after discretization, the fermion fields $\chi_p$ only transform under a subgroup of $G_{PS}$ (or $G_{LR}$) in which the local Lorentz group $Spin(4)$ is locked to the internal symmetry group $SU(2)_{int}^{R}\times SU(2)_{int}^{L}$.  Indeed, a particular non-zero value of this field (or its vev $\langle\alpha\rangle$) corresponds to a particular locking of these two groups.  An interesting question is whether, if one promotes this field to a genuinely independent dynamical field, with its own kinetic term, and integrated over in the path integral, one might obtain a phase (presumably where $\langle \alpha\rangle=0$) in which the symmetries become unlocked, and the full desired symmetry $G_{PS}$ (or $G_{LR}$) is obtained (as it is in the continuum theory).  
    
    Relatedly, note that a certain quantity built from the compensator ($\bar{\alpha}\alpha$) transforms like a scalar field, and a natural speculation is that this might play the role of an intrinsic Higgs field (of geometric origin) in this theory.  And this, in turn, may suggest a new picture for how the Higgs field and the Wick rotation from Euclidean to Lorentzian signature are intertwined. This seems reminiscent of the perspective advocated in \cite{Woit:2021bmb, Woit:2023idu}.

    \item In this paper, we have been led to consider a set of four copies of the complex-valued reduced KD spinor, which together describe a single generation of fermions.  In the minimal left-right-symmetric model, one of these copies corresponds to the leptons, while the other three copies correspond to the three colors of quarks.  In the Pati-Salam model (where one reinterprets the leptons as the fourth color of quark) the four copies simply correspond to four colors of quarks.  
    
    This all suggests a possible octonionic reinterpretation, where these four complex-valued reduced KD spinors are reinterpreted as a single {\it octonion}-valued reduced KD spinor.  After all, it is well known that choosing a complex structure on the octonions is equivalent to choosing a preferred unit imaginary octonion, and hence an embedding of the complex numbers $\mathbb{C}$ within the octonions $\mathbb{O}$.  Within the full automorphism group of the octonions ($G_2$), the subgroup that preserves this choice is then $SU(3)$, and the octonions transform under this subgroup as $\mathbb{O}=\mathbb{C}+\mathbb{C}^{3}$, just like a lepton ($\mathbb{C}$, inert) and three colors of quark ($\mathbb{C}^3$, a triplet).

    \item In this work we have so far focused on formulating the continuum and discrete action for the fermions (and their couplings to gauge fields and gravity). To make the theory fully realistic (to include dynamical scalar fields, gauge fields, and gravity) we would have to include appropriate terms in the action describing the dynamics of those fields as well. One can write the Yang-Mills action by summing over the Wilson loops with the gauge connection; similarly, one can write the Einstein-Hilbert action where the Wilson loop of the spin-connection gives the Riemann tensor \cite{Vaibhav:2025lat}. It is then possible to perform lattice QFT calculations on curved spacetime \cite{Brower:2022ylm}, and the nice discretization described in this paper in terms of discrete exterior calculus turns out to be crucial \cite{Benn:1987fw, Eftimiades:2014kah, Sushch:2013lfa}. There have also been attempts to do quantum gravity (\textit{i.e.} summing over all possible simplicial complexes in Euclidean signature) with Kahler-Dirac fields \cite{Dai:2026awi}.

    \item After the first version of this manuscript appeared on the arXiv, Mithat Unsal wrote to draw our attention to very interesting connections between the issues that arise here in putting Pati-Salam on the lattice, and those that arose in earlier work putting supersymmetry on the lattice (see \cite{Unsal:2006qp, Catterall:2007kn, Unsal:2008kx}, and particularly Appendix A in \cite{Unsal:2006qp}, and Fig.~1 and Sec. 8.2 in \cite{Unsal:2008kx}).  
\end{enumerate}

\acknowledgments
We thank John Baez, John Barrett, Simon Catterall, Wei-Ning Deng, Gurtej Kanwar, Alessandro Mariani, Hersh Singh, Shu Heng Shao, Ryan Thorngren, Neil Turok, Raju Venugopalan, and Edward Witten for helpful discussions.  VV is supported by the School of Physics and Astronomy Studentship at the University of Edinburgh. LB is supported by STFC Consolidated Grant ‘Particle Physics at the Higgs Centre,’. Perimeter Institute is supported by the Government of Canada, via Innovation, Science and Economic Development, Canada and by the Province of Ontario via the Ministry of Research, Innovation and Science.

{\bf AI Statement:} This paper was written with old-fashioned human fingers, and the ideas were developed by old-fashioned human brains over the past several years, although discussions with Claude over the past month or so were very helpful in sorting out various sign conventions used throughout the paper,  understanding various results about anomalies and reflection positivity, and offering suggestions on previous drafts of this manuscript. We would also like to thank Edinburgh Language Model (ELM) for providing us access to Open-AI Codex which was used to generate the figures and find typos.

\appendix

\section{Anomalous global axial symmetries}
\label{App:Anomalies}

The action in \eqref{KD_action_spinor_reduced_curved_space} has two global chiral symmetries corresponding to the two different chirality operators. Firstly, remember that we require the chirality operator $\Gamma$ to anti-commute with the KD operator such that $\{\Gamma, d - \delta\} = 0$. This is possible in two ways: the twisted chirality operator $\Gamma\Phi \leftrightarrow \gamma^5\Psi\gamma^5$ anti-commutes with both $d$ and $\delta$, whereas the usual chirality operator $\gamma^5$ swaps $d$ and $\delta$ such that $\gamma^5d = \delta\gamma^5$ and $\gamma^5\delta = d\gamma^5$ such that it still anti-commutes with $K = d-\delta$.

The action \eqref{KD_action_spinor_reduced_curved_space} is invariant under the usual global chiral symmetry $U(1)_A$:
\begin{eqnarray}
    \Psi \rightarrow e^{i\alpha\gamma^5}\Psi, \quad \bar\Psi \rightarrow \bar\Psi e^{i\alpha\gamma^5}.
\end{eqnarray}
However, there is an additional global twisted chiral symmetry $U(1)_{A'}$ which is described by the twisted chirality operator;
\begin{eqnarray}
    \Psi \rightarrow e^{i\alpha\gamma^5_{L}\otimes\gamma^5_R}\Psi, \quad \bar\Psi \rightarrow \bar\Psi e^{i\alpha\gamma^5_{L}\otimes\gamma^5_{R}}\,,
\end{eqnarray}
where $\gamma^5_L$ and $\gamma^5_R$ just denote the multiplication of the chirality operator $\gamma^5$ from left and right, respectively, such that the twisted chirality operator $\Gamma = \gamma^5_L\otimes \gamma^5_R$.

In the presence of background gravity or gauge fields, both these global symmetries are anomalous and the variation of the fermion measure can be calculated using the standard Fujikawa method with a heat-kernel regulator. If we do this for the usual covariant Dirac operator where the spin connection acts from the left then the anomaly (for $4$ copies of a Dirac fermion) is captured by the Pontryagin density:
\begin{eqnarray}
    \partial\star j_A = -\frac{1}{24\pi^2} R^{ab}\wedge R_{ab}\,,
\end{eqnarray}

where $R^{ab} = \frac{1}{2}R^{ab}_{\mu\nu}dx^{\mu}\wedge dx^{\nu}$ is the Riemann curvature two-form. However, if we consider the twisted Dirac operator where the spin connection acts as a commutator in the polyform interpretation, we obtain the Euler density \cite{Butt:2021brl}:
\begin{eqnarray}
    \partial\star j_{A'} = \frac{1}{16\pi^2}\epsilon_{abcd}R^{ab}\wedge R^{cd}
\end{eqnarray}

A couple of remarks are in order; while the first anomaly (associated with the ordinary Dirac operator) comes from the $\hat A$ genus and is the usual one expected from spinors, the second anomaly (associated with the twisted Dirac operator) is the parity even Euler density instead of the parity odd Pontryagin density. As has been explained in \cite{Witten:2015aba}, such parity even anomalies could violate reflection positivity. A realization of this can be seen in Lorentzian theory of Kahler-Dirac polyforms, which has negative norm states \cite{Boyle:2025vyl, Catterall:2026rew}. Another distinction between the two chiral symmetries is that the $\eta$-invariant vanishes identically for the twisted KD operator \cite{Nguyen:2024wck}. We have already argued that one must distinguish left and right $Spin(4)$ due to spin-statistics, this distinction naturally leads to the Pati-Salam group, there is little reason to worry about the pathological anomaly arising from the twisted symmetry. However, the anomaly for the twisted chiral symmetry can be preserved exactly on the lattice with the polyform interpretation.

We have seen that both of the global axial symmetries are anomalous and the change in charge is given by the topological invariants. For a usual gauge symmetry with field strength tensor $F^a_{\mu\nu}$, and N copies of reduced KD fermions the anomalous current is given by the second Chern character:
\begin{eqnarray}
    \Delta Q_A = \int \partial_{\mu}j^{\mu}_A = \frac{N}{32\pi^2}\int tr(F\wedge F) = Nk\,,
\end{eqnarray}
where $k = 1/(32\pi^2)\int tr(F\wedge F) \in \mathbb{Z}$ is the instanton number. Therefore, 
the global $U(1)_A$ symmetry is broken to $\mathbb{Z}_{N}$.

\section{Wick rotation of chiral fermions}\label{wick rotation section}
In this appendix, we show that although the Euclidean theory requires coupling a right-handed fermion with a left-handed fermion, it can still be interpreted as a chiral gauge theory as long as it comes from the correct Wick rotation from Lorentzian spacetime (see also \cite{Barrett:2024kyb}, as an interesting attempt to modify the chiral Euclidean action). Let us consider the free chiral action in Lorentzian signature where the $spin$ group $Spin(3,1)$ is given by complexified $SU(2)$, \textit{i.e.}, $Sl(2,\mathbb{C})$.
\begin{eqnarray}
    S = \int d^4x \bar\Psi \slashed{\partial}P_L\Psi\,,
\end{eqnarray}
where $\bar\Psi = \Psi^{\dagger}\gamma^0$ is the requirement for Lorentz invariance and $P_L = \frac{1-\gamma_5}{2}$ is the projection operator for left-handed fermions (we are treating $\Psi$ and $\bar\Psi$ as Grassmann-valued and therefore there is no $i$ in the Dirac operator). The action can be written purely in terms of the left-handed Weyl fermion $\Psi_L$ and is given by:
\begin{eqnarray}
    S_{Weyl} = \int d^4x \Psi_L^{\dagger}\sigma^{\mu}\partial_{\mu}\Psi_L\,.
\end{eqnarray}
We path-integrate over the Grassmann-valued chiral fermions to get the generating functional for the theory:
\begin{eqnarray}
    Z(J^{\dagger}, J) = \int D\Psi_L^{\dagger}D\Psi_Le^{iS_{Weyl} + i\int d^4x (J^{\dagger}\Psi_L^{\dagger} + J\Psi_L)}\nonumber\\
\end{eqnarray}
The propagator can then be obtained from the generating function in the following way:
\begin{eqnarray}
    \langle 0|\Psi_L^{\dagger}\Psi_L|0\rangle &=& \frac{1}{Z(0,0)}\frac{\partial^2Z(J^{\dagger},J)}{\partial J^{\dagger}\partial J}\Bigg|_{J^{\dagger} = J = 0}\\
    &=& (i\sigma^{\mu}\partial_{\mu})^{-1}
\end{eqnarray}
where $Z(0,0) = det(i\sigma^{\mu}\partial_{\mu})$ is the vacuum generating function that contains all the bubble diagrams.

We want to now Wick rotate to Euclidean signature, where the $spin$ group is now a direct product between two distinct $SU(2)$ groups, \textit{i.e.}, $Spin(4)\cong SU(2)_R\times SU(2)_L$. We follow the standard Wick rotation procedure by analytically continuing the time direction:
\begin{eqnarray}
    x^0\rightarrow ix^4_E\,,\quad x^i\rightarrow x^i_E\\
    \gamma^0\rightarrow i\gamma^4_E\,,\quad \gamma^i\rightarrow \gamma^i_E
\end{eqnarray}
The Euclidean chirality operator is defined as:
\begin{eqnarray}
    \gamma^5_E = -\gamma^1_E\gamma^2_E\gamma^3_E\gamma^4_E\,,
\end{eqnarray}
such that it is the same as the Lorentzian chirality operator, \textit{i.e.}, $\gamma^5_E = \gamma^5$. The Wick rotated Euclidean chiral action is given by:
\begin{eqnarray}
    S_E = \int id^4x_E \bar\Psi \gamma^{\mu}_E\partial_{\mu}P_L\Psi\,,
\end{eqnarray}
where $\bar\Psi$ should now be treated as an independent field, unrelated to $\Psi$ by the relation $\bar\Psi = \Psi^\dagger\gamma^0$. This is because of the difference between the Euclidean and Lorentzian $spin$ groups. The chiral Euclidean action can be written in terms of the Weyl fields as:
\begin{eqnarray}
    S_E = \int d^4x_E \bar\Psi_Ri\sigma^{\mu}_E\partial_{\mu}\Psi_L\,.
\end{eqnarray}
Note that unlike the Lorentzian Weyl action, the Euclidean Weyl action couples a right-handed field with a left-handed field. For a generic Euclidean action, the right-handed fermion is unrelated to the left-handed fermion, but for a Euclidean action that has been Wick-rotated from Lorentzian space, $\bar\Psi_R = \Psi_L^\dagger$. The path-integral is given by:
\begin{eqnarray}
    Z_E(J_R,J_L) = \int D\bar\Psi_RD\Psi_L e^{-S_E + \int d^4x_E(J_R\bar\Psi_R+J_L\Psi_L)}\,,\nonumber\\
\end{eqnarray}
from which we get the following propagator for Euclidean chiral fermions:
\begin{eqnarray}
    \langle 0|\bar\Psi_R\Psi_L|0\rangle &=& \frac{1}{Z_E(0,0)}\frac{\partial^2Z_E(J_R,J_L)}{\partial J_R\partial J_L}\Bigg|_{J_R = J_L = 0}\\
    &=& (i\sigma^{\mu}_E\partial_{\mu})^{-1}\,.
\end{eqnarray}
Firstly, note that the Euclidean partition function $Z_E(0,0) = det(i\sigma^{\mu}_E\partial_{\mu})$ is only well-defined up to a phase. This is because the Euclidean Dirac operator is not an endomorphism on the space of left-handed spinors. Under a basis transformation $\Psi_L\rightarrow U\Psi_L$ and $\bar\Psi_R\rightarrow\bar\Psi_RV^\dagger$, the partition function transforms with the phase $e^{i\phi} = det(VU^\dagger)$. The Euclidean phase is important and is related to topological invariants in the Lorentzian space which capture the anomaly of a theory \cite{Bilal:2008qx}. However, the $2$-point function (or any amplitude more generally) is still independent of this phase because we have divided the variation $\frac{\partial^2Z_E(J_R,J_L)}{\partial J_R\partial J_L}$ by $Z_E(0,0)$. The propagator in Euclidean space can be simply Wick rotated to obtain the Lorentzian propagator.

\bibliographystyle{JHEP}
\bibliography{references}

\end{document}